\documentclass[amsmath,amssymb,aps,10pt,prd,twocolumn,letterpaper,nofootinbib,balancelastpage,notitlepage,superscriptaddress,floatfix,preprintnumbers]{revtex4-2}
\usepackage{xcolor}     
\usepackage{graphicx}	
\usepackage{ragged2e}	
\usepackage{bm}		    
\usepackage[sort&compress]{natbib}	 	
	\setcitestyle{square,numbers,comma}	
\usepackage[hidelinks]{hyperref}
\hypersetup{pdfsubject={2026-12-01-r18}}	
\newcommand{\tabref}[2][]{Tab{#1}.~\ref{tab:#2}}		
\newcommand{\figref}[2][]{Fig{#1}.~\ref{fig:#2}}		
\newcommand{\secref}[2][]{Sec{#1}.~\ref{sec:#2}}		
\newcommand{\appref}[2][x]{Appendi{#1}~\ref{app:#2}}	
\renewcommand{\eqref}[2][]{Eq{#1}.~(\ref{eq:#2})}		
\newcommand{\eqrefRange}[2]{Eqs.~(\ref{eq:#1})--(\ref{eq:#2})}		
\newcommand{\citeR}[2][]{Ref{#1}.~\cite{#2}}			
\newcommand{\A}{\mathcal A}
\newcommand{\eq}{\mathrm{eq}}
\newcommand{\GDB}{\Gamma_{D,B}}
\newcommand{\GDBB}{\Gamma_{D,\bar B}}
\newcommand{\GDDB}{\Gamma_{D,\Delta B}}
\newcommand{\GDO}{\Gamma_{D,0}}
\newcommand{\GeV}{\,\mathrm{GeV}}
\newcommand{\GSB}{\Gamma_{S,B}}
\newcommand{\GSBB}{\Gamma_{S,\bar B}}
\newcommand{\GSO}{\Gamma_{S,0}}
\newcommand{\GSoff}{\Gamma_{S,\mathrm{off}}}
\let\Im\relax\DeclareMathOperator{\Im}{\text{Im}}
\newcommand{\LL}{\mathcal L}
\newcommand{\M}{\mathcal M}
\newcommand{\Mpl}{M_\mathrm{pl}}
\newcommand{\nl}{\nonumber \\ & \quad }
\newcommand{\p}{\mathbf p}
\let\Re\relax\DeclareMathOperator{\Re}{\text{Re}}
\newcommand{\TeV}{\,\mathrm{TeV}}
\DeclareMathOperator{\Tr}{\text{Tr}}

\begin{document}

\title{Low-scale baryon-portal baryogenesis}
\date{\today}
\author{Saarik Kalia}
\email{skalia@uchicago.edu}
\affiliation{Institut de F\'isica d’Altes Energies (IFAE), The Barcelona Institute of Science and Technology, Campus UAB, 08193 Bellaterra (Barcelona), Spain}
\affiliation{Enrico Fermi Institute and Leinweber Institute for Theoretical Physics, The University of Chicago, Chicago, IL 60637, USA}
\affiliation{Theory Division, Fermi National Accelerator Laboratory, Batavia, IL 60510, USA}
\author{Zhen Liu}
\email{zliuphys@umn.edu}
\affiliation{School of Physics \& Astronomy, University of Minnesota, Minneapolis, MN 55455, USA}
\author{Maxim Pospelov}
\email{pospelov@umn.edu}
\affiliation{School of Physics \& Astronomy, University of Minnesota, Minneapolis, MN 55455, USA}
\affiliation{William I. Fine Theoretical Physics Institute,University of Minnesota, MN 55455, United States}
\affiliation{Theoretical Physics Department, CERN, 1 Esplanade des Particules, CH-1211 Geneva 23, Switzerland}
\preprint{UMN-TH-4605/26}
\preprint{FERMILAB-PUB-26-0850-T}

\begin{abstract}
We propose a simple model of low-scale baryogenesis based on baryon-number-changing transitions mediated by dark sector particles. We introduce two singlet Majorana fermions which decay to quarks via a colored scalar mediator.  The heavier Majorana fermion decays asymmetrically via the interference of tree- and loop-level contributions.  Because the fermion couples to quarks through a higher-dimensional operator, it can decouple while relativistic and decay at late times, thereby avoiding Boltzmann suppression and washout effects.  We compute the decay asymmetry and study the cosmological evolution of this model.  We find that, if the fermions couple to heavier quark combinations, such as $dsc$ or $udb$, and there is a mild hierarchy between the couplings of the two fermions, $\kappa_1/\kappa_2\sim3\times10^{-4}$, then successful baryogenesis can be achieved with fermion masses of order GeV and colored scalar masses of order TeV.    The lighter, more strongly interacting fermion provides a target for dedicated collider searches, while the virtual exchange of the same particle may result in an observable $\Delta B = 2$ rate for low-energy nucleon annihilation.
\end{abstract}

\maketitle

\section{Introduction}
\label{sec:introduction}

The observable universe is primarily composed of matter, with negligible amounts of antimatter present.  Current cosmological observations indicate a small baryon asymmetry~\cite{Olive_2014,Planck:2018vyg}
\begin{equation}
    Y_{\Delta B,\mathrm{obs}}=\frac{n_B-n_{\bar B}}s=8.7\times10^{-11},
\end{equation}
where $n_B,n_{\bar B}$ are the number densities of baryons/anti-baryons, and $s$ is the entropy density of the universe.  One of the main outstanding problems in fundamental physics is to understand how this asymmetry was generated, given that baryon-number-symmetric initial conditions are favored by cosmic inflation.  This unknown mechanism is referred to as \emph{baryogenesis}.  Sakharov identified three conditions which any viable model for baryogenesis must exhibit: baryon number violation, charge-parity (CP) violation, and out-of-equilibrium dynamics~\cite{Sakharov:1967dj}.  While all of these properties are present in the Standard Model (SM), they are insufficient to generate the observed abundance~\cite{Kuzmin:1985mm,GAVELA_1994,Huet_1995}.  As such, new physics  is required to achieve baryogenesis.

Original models of baryogenesis were based on the baryon-number-violating (BNV) decays of very heavy particles, motivated by models of grand unification (see {\em e.g.} the review \cite{Dolgov:1981hv}). Subsequently, it was realized that the models where $B-L$ is conserved in such decays experience strong suppression of the resulting asymmetry due to $B+L$ violation by sphalerons \cite{Klinkhamer:1984di,Kuzmin:1985mm}. 

A more flexible class of baryogenesis mechanisms is known as \emph{leptogenesis} (see {\em e.g.} extensive reviews~\cite{Davidson_2008,Buchmuller_2005}).  In these models, new degrees of freedom are introduced to generate a lepton asymmetry, which is subsequently transferred to a baryon asymmetry via electroweak (EW) sphalerons.  The original leptogenesis proposal~\cite{Fukugita:1986hr} introduces (at least) two heavy SM-singlet Majorana fermions, known as right-handed neutrinos (RHN), which decay preferentially to leptons over anti-leptons.  The Majorana masses of the RHN provide explicit lepton number violation that allows for an asymmetry in the decay rates.  Importantly, the decay asymmetry can only be seen at one-loop order and requires CP violation in the Yukawa couplings of the RHN.  In this way, Sakharov's first two conditions are satisfied.%
\footnote{Technically, the first condition relates to baryon number violation rather than lepton number violation.  The former is provided by the EW sphalerons.}
In order to satisfy the third condition, the decays must occur out of equilibrium.  Therefore, it is important to consider the cosmology of the model, and to account for processes, such as inverse decays, that may wash out the lepton asymmetry~\cite{Luty_1992,Buchmuller:2002rq,Buchmuller_pedestrians}.  Leptogenesis has the additional benefit that it naturally occurs within the seesaw framework to generate neutrino masses~\cite{Minkowski:1977sc,Yanagida:1979as}.  Several other schemes for leptogenesis have been proposed, such as decay models with different field content~\cite{Magg:1980ut,Mohapatra_1981,Lazarides_1981,Foot:1988aq,Ma_1998,Cui_2012} or models which generate an asymmetry through oscillations rather than decays~\cite{Akhmedov_1998,Asaka_2005,Drewes_2018}.

While leptogenesis is a compelling paradigm, it cannot be probed directly, as the simplest scenarios predict RHN masses $\gtrsim10^9\GeV$~\cite{Luty_1992,Buchmuller:2002rq,Davidson_2002}, making prospects for production/detection particularly bleak.  There are multiple reasons why leptogenesis prefers high mass/temperature scales.  The first is that the lepton asymmetry must be generated while EW sphalerons are active, before their freeze-out around the EW scale.  The second is that the low observed masses of the (left-handed) neutrinos provide an additional phenomenological constraint.  In the seesaw paradigm, this constraint is more easily satisfied for higher RHN masses.  Finally, at fixed Yukawa couplings, the effect of washout processes is more significant for lower RHN masses because the decays occur at lower temperatures, when the Hubble rate is smaller.

In this work, we show that low-scale baryogenesis can be achieved by coupling new fermions directly to the baryonic sector.  The model we propose is similar to the leptogenesis scenario described above, but instead of decaying to leptons, the heavy Majorana fermions decay to quarks.  By directly coupling to baryons, we naturally avoid the above constraints from the EW phase transition and induced neutrino masses.  More specifically, we introduce two SM-singlet Majorana fermions which couple to quarks via a colored scalar mediator.  The heavier Majorana fermion can decay preferentially to quarks over anti-quarks, via the interference of the tree-level and one-loop diagrams shown in \figref{decay}.  As in leptogenesis, the decay asymmetry requires that the couplings of the model violate both baryon number and CP.

The model is based on new neutral fermions that can mix with neutral SM baryons, and the most straightforward  UV completion is in terms of colored scalar fields. Such models were addressed recently in the literature devoted to ``dark neutrons" \cite{Fornal:2018eol,Alonso-Alvarez:2021oaj,Baym:2018ljz,McKeen:2018xwc,McKeen:2020oyr}. The model considered here is very similar to \citeR{Fornal:2018eol}, but with an additional source of the fermion number breaking by the Majorana mass. If all additional states are heavier than the SM baryon mass scale, the manifestation of baryon number violation is expected to show up in $\Delta B = 2$ processes. 

One notable difference of this model from leptogenesis is its cosmology.  Because the Majorana fermions couple to quarks through irrelevant (dimension-six) operators, their scattering rates decrease relative to the Hubble rate  as the universe cools.  For a sufficiently high reheating temperature, they begin in equilibrium and drop out of equilibrium at lower temperatures (see also \citeR{Garces_2026}).  This is in contrast to the marginal (dimension-four) Yukawa couplings in leptogenesis, whose scattering rates grow relative to the Hubble rate  as the universe cools (in the relativistic regime).  As a result, our model can achieve a simple cosmological scenario, where the heavier Majorana fermion decouples before becoming non-relativistic (thereby avoiding Boltzmann suppression) and later decays out of equilibrium (thereby avoiding large washout effects).  This cosmology naturally satisfies Sakharov's third condition while avoiding cosmological suppressions, allowing the model to work for much lower masses than in the simplest thermal leptogenesis scenario.  An important requirement to achieve low-scale baryogenesis will be that the coupling of the heavier Majorana fermion must be small, so that the fermion decouples early, while the coupling of the lighter fermion must be large, as it controls the decay asymmetry. Also notice that the analogue of the stringent RHN Yukawa coupling constraints is not applicable in the baryon case, which also allows us to achieve baryogenesis below the EW scale. 

Other baryogenesis mechanisms leveraging interactions with quarks/baryons have been proposed in the literature, in the context of the dark sectors~\cite{Kosower_1984,Cui_2012,Dev_2015,Aitken_2017,Allahverdi_2018,Elor_2019,Nelson_2019,Asaka_2020,Fujikura_2024,Bittar1,Bittar2}. Earlier, baryogenesis scenarios based on $R$-parity violating supersymmetric models were also considered (see {\em e.g.} \citeR[s]{Sarkar:1996sn,Huber:2005iz,CuiSundrum_2012}) that bear some resemblance to mechanisms explored in our paper. Of particular note are \citeR[s]{Claudson_1984,Cheung_2013,Cui_2013,Baldes_2014}, which consider the same model discussed in this work (and some supersymmetric embeddings).  These references focus on the case where all couplings are comparable, and find that fermion masses $\gtrsim\TeV$ are required to produce the observed baryon asymmetry.  In our work, we will allow a mild hierarchy between fermion couplings, which will enable masses as low as $\sim\GeV$. To our knowledge, the mechanism proposed in this work contains the simplest field content among GeV-scale models.  We also compute the decay asymmetry and provide a cosmological treatment of the baryon asymmetry generation. 

This work is organized as follows.  In \secref{model}, we define the model considered in this work and show that it allows for asymmetric decays of the heavier Majorana fermion into quarks.  In \secref{cosmo}, we derive the cosmological evolution of the model and compute the parameters which generate the correct baryon asymmetry.  In \secref{pheno}, we discuss phenomenological constraints on the model.  \figref[s]{parameter} and \ref{fig:parameter_flavors} show the available parameter space for this model, which can access low mass scales depending on the flavors of quarks to which the fermions couple.  In \secref{discussion}, we review the essential features of our model and discuss future search techniques which may be able to probe it. \appref{asym} details the decay-asymmetry calculation, and \appref{cosmo_evol} gives the cosmological evolution.  We make all the code used to generate the figures in this work publicly available on Github~\cite{github}.

\section{Model}
\label{sec:model}

Our model introduces two new SM-singlet Majorana fermions $\psi_1,\psi_2$, which couple to quarks via a heavy colored scalar mediator $\phi$.  The complete SM charges of these fields and the relevant SM fields are enumerated in \tabref{charges}.  The Lagrangian for this model is given by%
\footnote{Throughout this work, we will use two-component spinor notation.  In the massless limit, the charge-conjugate quark field $q^c$ creates a positive-helicity quark $q$ or annihilates a negative-helicity antiquark $\bar q$.  For the Majorana field $\psi_\alpha$, we will refer to both degrees of freedom by $\psi_\alpha$.}
\begin{align}\label{eq:lagrangian_uv}
    \LL&\supset M^2|\phi|^2+m_\alpha\psi_\alpha\psi_\alpha\nl
    +\kappa_{\alpha,i}\phi^*\psi_\alpha u^c_i+\lambda_{ij}\phi d_i^cd^c_j+h.c.,
\end{align}
where $\alpha=1,2$ runs over the indices of the new singlet fields, and $i,j=1,2,3$ run over the flavors of up- and down-type quarks. Color indices are suppressed and not shown.  Note that the color indices in the final term are contracted totally antisymmetrically, so $\lambda_{ij}$ must be antisymmetric as well.  For simplicity, in this work, we will treat all quarks as massless.\footnote{The massless-quark approximation requires the relevant temperatures and decay energy releases to be sufficiently above the quark masses and the QCD confinement scale.  For couplings to $c,b$ and $m_1,m_2\sim\GeV$, finite masses can suppress or close the assumed decay and scattering channels.  We do not consider couplings to $t$ in this work.} 

The model we analyze in this paper is not unique. We use only the $SU(2)$ singlet (right-handed) quark fields, but the model could also be generalized to the $SU(2)$ doublets.  Perhaps more consequentially, the current choice of the Lagrangian in \eqref{lagrangian_uv} requires the introduction of at least two generations of quarks because of the antisymmetry of $\lambda_{ij}$. If instead we opt for a colored scalar $\chi$ with $U(1)_Y$ charge of $1/3$, then one could build a very similar Lagrangian for a single generation of quarks:
\begin{align}\label{eq:lagrangian_uv_2}
    \LL&\supset M^2|\chi|^2+m_\alpha\psi_\alpha\psi_\alpha\nl
    +\kappa_{\alpha}\chi^*\psi_\alpha d^c+\lambda\chi d^cu^c+h.c.
\end{align}
In this paper, we choose to work with \eqref{lagrangian_uv}.  \citeR{Claudson_1984} explores a similar baryogenesis treatment with \eqref{lagrangian_uv_2}, which leads to some physical differences discussed at the end of this section.

As is often the case in the context of beyond-SM physics, the assignment of baryonic charge is ambiguous.  We may assign baryonic charges $2/3$ to $\phi$ and 0 to $\psi_\alpha$.  With this assignment, we see that the third term in \eqref{lagrangian_uv} violates baryon number, while the final term preserves it.

\begin{table}[t]
    \centering
    \begin{tabular}{c|c|c|c|c}
        &$SU(3)$&$SU(2)_L$&$U(1)_Y$&$U(1)_B$\\\hline
        $u_i^c$&$\bar{\mathbf 3}$&$\mathbf 1$&$-2/3$&$-1/3$\\
        $d_i^c$&$\bar{\mathbf 3}$&$\mathbf 1$&$1/3$&$-1/3$\\
        $\phi$&$\bar{\mathbf 3}$&$\mathbf 1$&$-2/3$&$2/3$\\
        $\psi_\alpha$&$\mathbf 1$&$\mathbf 1$&$0$&$0$\\
    \end{tabular}
    \caption{SM charges and baryon numbers of (charge-conjugate) quark fields and new fields}
    \label{tab:charges}
\end{table}

In this work, we will fix the hierarchy $M\gg m_1>m_2$.  At energies much below $M$, \eqref{lagrangian_uv} gives rise to the infrared (IR) Lagrangian
\begin{align}\label{eq:lagrangian_ir}
    \LL&\supset m_\alpha\psi_\alpha\psi_\alpha+\frac{D_{\alpha,i,jk}}{M^2}(\psi_\alpha u_i^c)(d_j^cd_k^c)\nl+\frac{K_{\alpha\beta,ij}}{M^2}(\psi_\alpha u_i^c)(\psi_\beta^\dagger u_j^{c\dagger})\nl+\frac{L_{ijk\ell}}{M^2}(d_{i,a}^cd_{j,b}^c)(d_{k,a}^{c\dagger}d_{\ell,b}^{c\dagger})+h.c.
\end{align}
Here parentheses indicate spinor contractions, and in the last term we make the contraction of the color indices $a,b=1,2,3$ explicit.  The second term in \eqref{lagrangian_ir} is baryon-violating, while the third and fourth are baryon-conserving. Notice that the second term can cause mixing between $\psi_\alpha$ fermions and baryonic states. The lowest mass baryon state that can mix with $\psi_\alpha$ in the context of \eqref{lagrangian_uv} is the $\Lambda$ baryon, and for \eqref{lagrangian_uv_2}, it is the neutron. The IR couplings in \eqref{lagrangian_ir} are related to the ultraviolet (UV) couplings in \eqref{lagrangian_uv} via
\begin{align}\label{eq:couplingD}
    D_{\alpha,i,jk}&=\kappa_{\alpha,i}\lambda_{jk},\\
    K_{\alpha\beta,ij}&=\kappa_{\alpha,i}\kappa_{\beta,j}^*,\\
    L_{ijk\ell}&=2\lambda_{ij}\lambda_{k\ell}^*.
\label{eq:couplingL}\end{align}
The symmetry properties of the UV couplings imply the following symmetries of the IR couplings
\begin{align}
    D_{\alpha,i,jk}&=-D_{\alpha,i,kj},\\
    K_{\alpha\beta,ij}&=K_{\beta\alpha,ji}^*,\label{couplingK}\\
    L_{ijk\ell}&=-L_{jik\ell}=-L_{ij\ell k}=L_{k\ell ij}^*.
\end{align}

\begin{figure*}[t]
\includegraphics{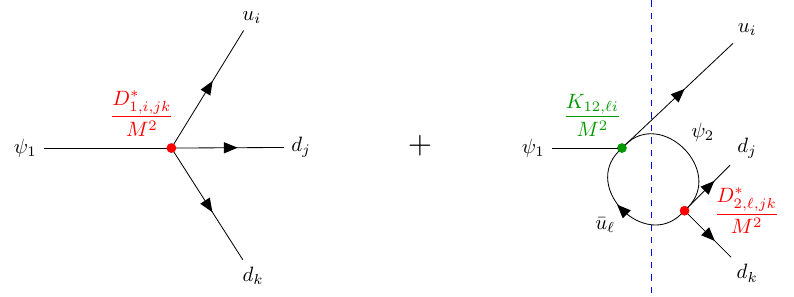}
\caption{\label{fig:decay}%
    Tree-level and one-loop contributions to decay of $\psi_1$ to up- and down-type quarks.  Flavor indices are denoted by $i,j,k,\ell$.  (Note that the down-type quarks must be of different flavors, $d_j\neq d_k$.)  Arrows indicate flow of baryon number.  Red vertices represent the baryon-violating interaction in \eqref{lagrangian_ir}, while the green vertex represents a baryon-conserving one.  An asymmetry can arise between the rates for $\psi_1\rightarrow udd$ and its CP-conjugate process $\psi_1\rightarrow\bar u\bar d\bar d$ under two conditions: a relative complex phase between the couplings $D_{1,i,jk}$ and $K_{12,\ell i}^*D_{2,\ell,jk}$, and a nonzero imaginary part of the one-loop diagram.  The blue dashed line shows how the one-loop diagram can be cut to form two on-shell processes (if $m_1>m_2$), which implies the existence of the latter.}
\end{figure*}

The baryon asymmetry in our model is generated through asymmetric decays of $\psi_1$ particles.  With the chosen mass hierarchy, $\psi_1$ has two possible decays: a baryon-conserving decay $\psi_1\rightarrow\psi_2u\bar u$ and a baryon-violating decay $\psi_1\rightarrow udd$.%
\footnote{In the main text, we will suppress explicit quark flavor indices when writing decay/scattering processes, but they are still relevant.  For instance, recall that the process $\psi_1\rightarrow u_id_jd_k$ must actually involve two different down-type quarks $d_j\neq d_k$.}
The latter receives corrections from loop diagrams involving intermediate $\psi_2$ particles, as shown in \figref{decay}, which can allow for an asymmetry between the decay $\psi_1\rightarrow udd$ and its CP-conjugate process $\psi_1\rightarrow\bar u\bar d\bar d$.

Let us write the tree-level and one-loop contributions to the amplitude for $\psi_1\rightarrow udd$ as
\begin{equation}\label{eq:decay_amp}
    \M(\psi_1\rightarrow udd)=c_0\A_0+c_1\A_1.
\end{equation}
Here we have decomposed each contribution into coefficients $c_n$, which depend only on the couplings in \eqrefRange{couplingD}{couplingL}, and the rest of the amplitude $\A_n$.  The CP-conjugate process has amplitude
\begin{equation}\label{eq:antidecay_amp}
    \M(\psi_1\rightarrow\bar u\bar d\bar d)=c_0^*\A_0+c_1^*\A_1.
\end{equation}
The rates for the decays to baryons and anti-baryons, respectively, are given by
\begin{align}\label{eq:decay_rate}
    \GDB&=\frac1{2m_1}\int d\Pi_{234}\tilde\delta_{1,234}|\M(\psi_1\rightarrow udd)|^2,\\
    \GDBB&=\frac1{2m_1}\int d\Pi_{234}\tilde\delta_{1,234}|\M(\psi_1\rightarrow\bar u\bar d\bar d)|^2,
\label{eq:antidecay_rate}\end{align}
where we have introduced notations for the phase-space integrals and momentum conservation delta function\footnotemark
\begin{align}
    d\Pi_{i_1\ldots i_n}&=\prod_{i_1,\ldots,i_n}\frac{d^3\p_i}{2E_i(2\pi)^3},\\
    \tilde\delta_{i_1\ldots i_n,j_1\ldots j_n}&=(2\pi)^4\delta^{(4)}\Big(\sum_{i_1,\ldots,i_n} p_i-\sum_{j_1,\ldots,j_n}p_j\Big).
\end{align}

We define the \emph{decay asymmetry} of $\psi_1$ as the net baryon number generated per decay,
\begin{equation}\label{eq:asym_def}
    \epsilon\equiv\frac{\GDDB}{\GDB+\GDBB+\GDO},
\end{equation}
where $\GDDB=\GDB-\GDBB$ and $\GDO$ represents the rate of the baryon-conserving decay $\psi_1\rightarrow\psi_2u\bar u$.  It is clear from \eqrefRange{decay_amp}{antidecay_rate} that the decay asymmetry is proportional to
\begin{equation}
    \epsilon\propto\Im[c_0c_1^*]\int d\Pi_{234}\tilde\delta_{1,234}\Im[\A_0^*\A_1].
\end{equation}
As in the case of leptogenesis~\cite{Davidson_2008}, there are two requirements for a nonzero decay asymmetry.  First, we require a relative \emph{weak phase} between the coupling coefficients $c_0$ and $c_1$.  In our model, this arises from the different phases of the complex coefficients in \eqref{lagrangian_uv}, and more specifically, from $\kappa_{\alpha,i}$.  Second, we require a relative \emph{strong phase} between the amplitudes $\A_0$ and $\A_1$, {\em i.e.} the one-loop contribution must have a nonzero imaginary part.  According to the Cutkosky rules, this occurs when the loop diagram can be cut along an on-shell intermediate state, as shown by the blue dashed line in \figref{decay}.  Note that this intermediate state can only be put on-shell if $m_1>m_2$.  For this reason, $\psi_2$ has no decay asymmetry at one-loop order.  In \appref{asym}, we compute the decay asymmetry of $\psi_1$ to be\vspace{2mm}
\begin{widetext}
\begin{align}\label{eq:eps1}
    \epsilon&=\frac{m_1^2}{16\pi M^2}\cdot\frac{\Im[D_{1,i,jk}^*K_{12,\ell i}^*D_{2,\ell,jk}]xg_1(x)}{|K_{12,ij}|^2g_1(x)-2\Re[K_{12,ij}K_{12,ji}]g_2(x)+|D_{1,i,jk}|^2}\\
    &=\frac{m_1^2}{16\pi M^2}\cdot\frac{\Im[(\vec\kappa_1^\dagger\vec\kappa_2)^2]\Tr[\lambda^\dagger\lambda]xg_1(x)}{|\vec\kappa_1|^2|\vec\kappa_2|^2g_1(x)-2\Re[(\vec\kappa_1^\dagger\vec\kappa_2)^2]g_2(x)+|\vec\kappa_1|^2\Tr[\lambda^\dagger\lambda]},
\label{eq:eps2}\end{align}
\clearpage
\end{widetext}
in terms of the IR and UV couplings, respectively.  We define the mass ratio $x=m_2/m_1<1$, and the functions $g_1,g_2$ are given in \eqrefRange{g1}{g2}.%
\footnotetext[5]{We decompose the four-momenta of particles into energy and three-momenta as $p_i=(E_i,\p_i)$.}%
\footnote{Note that \eqrefRange{eps1}{eps2} vanish both for $x=0$ and for $x=1$, for different reasons.  The explicit factor of $x$ arises because the loop-level contribution requires a chirality flip of $\psi_2$, so the decay asymmetry is proportional to $m_2$.  Meanwhile $g_1(1)=0$: if we cut the one-loop diagram as shown in \figref{decay}, the phase space for the on-shell intermediate state closes as $m_1\to m_2$, with $g_1(x)\simeq\frac{64}5(1-x)^5$ in that limit.}
In \eqref{eps1}, repeated indices are implicitly summed, while in \eqref{eps2}, we have introduced vector/matrix notation $(\vec\kappa_\alpha)_i=\kappa_{\alpha,i}$ and $(\lambda)_{jk}=\lambda_{jk}$.  In many contexts throughout this work, we will consider only one choice of quark flavors $i,j,k$ for simplicity.  In such contexts, we suppress the flavor indices and denote the three UV couplings as $\kappa_1,\kappa_2,\lambda$.

Finally, let us contrast our model with some similar models that have been proposed in the literature. \citeR{Aitken_2017} proposes a similar fundamental model to \eqref{lagrangian_uv}, but relies on a different mechanism to achieve low-scale baryogenesis.  Namely, they note that, below the QCD scale, \eqref{lagrangian_uv} allows for mixing between $\psi_{1,2}$ and SM baryons.  The resulting CP-violating oscillations between neutral heavy-flavor baryons and their antiparticles can generate a baryon asymmetry from an initially symmetric abundance.  Importantly, this mechanism requires an initial out-of-equilibrium abundance of the relevant SM baryon.  In order to produce this, \citeR{Aitken_2017} proposes the addition of a third Majorana fermion $\psi_3$.  By contrast, our mechanism generates the baryon asymmetry via decays rather than oscillations, and as we will see, two Majorana fermions are sufficient.

\citeR[s]{Bittar1,Bittar2} propose a similar mechanism to ours, where low-scale baryogenesis is achieved through asymmetric decays of a Majorana fermion into quarks.  In their case, the decay asymmetry also arises from the interference of a tree- and loop-level diagram.  However, \citeR[s]{Bittar1,Bittar2} only consider the baryon-violating coupling given by the second term in \eqref{lagrangian_ir}, which on its own is insufficient to generate a one-loop contribution to the decay $\psi_1\rightarrow udd$ (see \citeR{Dev_2015} for a two-loop construction).  Instead, their model requires the addition of a light scalar field.  By utilizing the baryon-conserving coupling given by the third term in \eqref{lagrangian_ir}, which arises naturally from the UV completion in \eqref{lagrangian_uv}, our model avoids the need to introduce additional fields.

The mechanisms described in \citeR[s]{Claudson_1984,Cheung_2013,Cui_2013,Baldes_2014} bear the most similarity to the one described in this work.  \citeR[s]{Cheung_2013,Baldes_2014} consider the same Lagrangian as in \eqref{lagrangian_uv}, while \citeR{Claudson_1984} considers the Lagrangian in \eqref{lagrangian_uv_2}, and \citeR{Cui_2013} considers a supersymmetric embedding of \eqref{lagrangian_uv_2} with $\psi_1$ the bino, $\psi_2$ the gluino, and $\chi$ a squark.  As in our mechanism, all generate a decay asymmetry through an interference between a tree- and loop-level diagram, though none derive the closed-form expression for the asymmetry in \eqrefRange{eps1}{eps2} [including the dependence on $m_1,m_2$].  One notable difference of the Lagrangian in \eqref{lagrangian_uv_2} is that it allows for additional UV completions of the IR loop diagram in \figref{decay}.  In particular, the UV completion considered in \citeR{Claudson_1984} does not require a chirality flip of $\psi_2$, so that the decay asymmetry persists in the $m_2\rightarrow0$ limit.  On the other hand, this diagram requires couplings to at least two quark generations in order to have a nonzero imaginary part.  Importantly, all these references restrict to the case $\kappa_1\sim\kappa_2\sim\lambda$.  As we will see, taking $\kappa_1\ll\kappa_2,\lambda$ allows for a more favorable cosmological scenario, so that effective baryogenesis can be achieved for lower masses.

\section{Cosmology}
\label{sec:cosmo}

\begin{figure*}[t]
\includegraphics[width=0.49\textwidth]{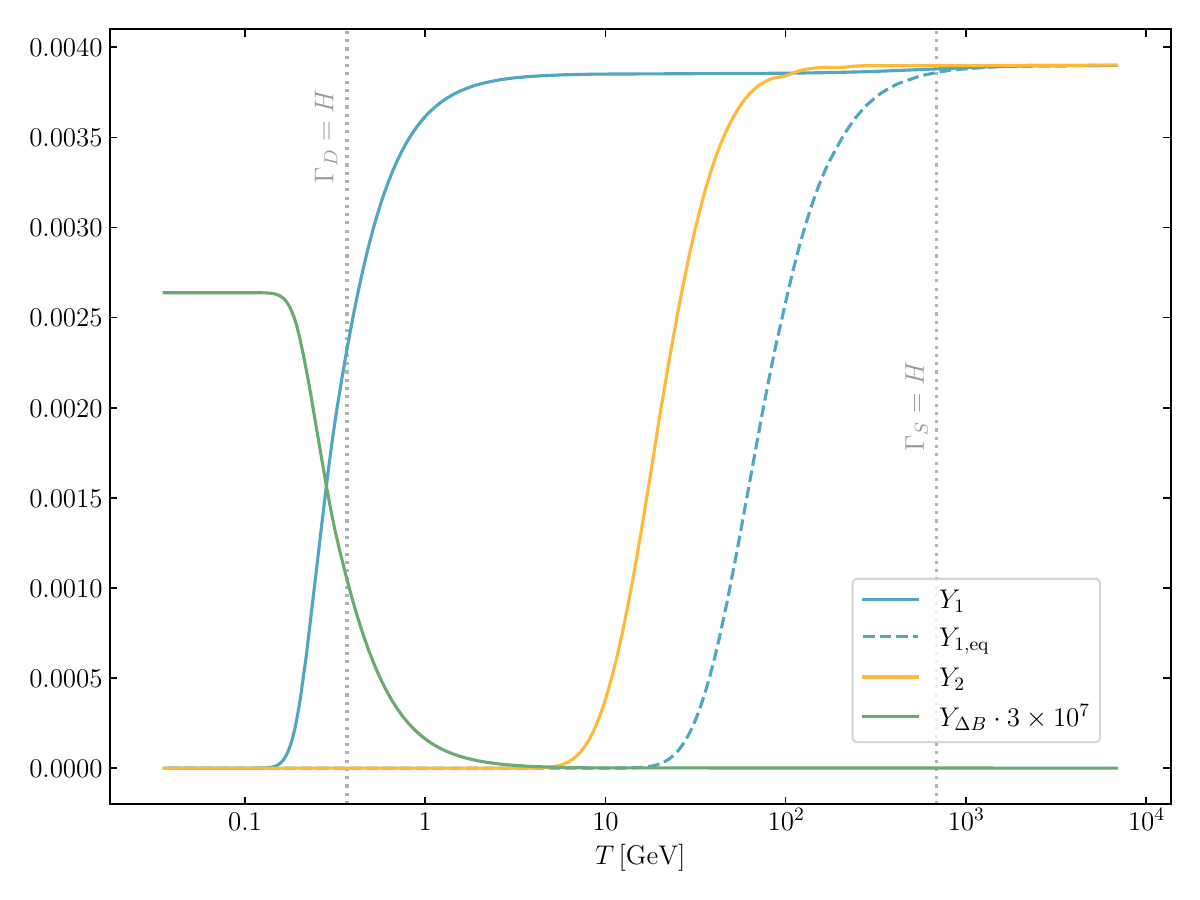}
\includegraphics[width=0.49\textwidth]{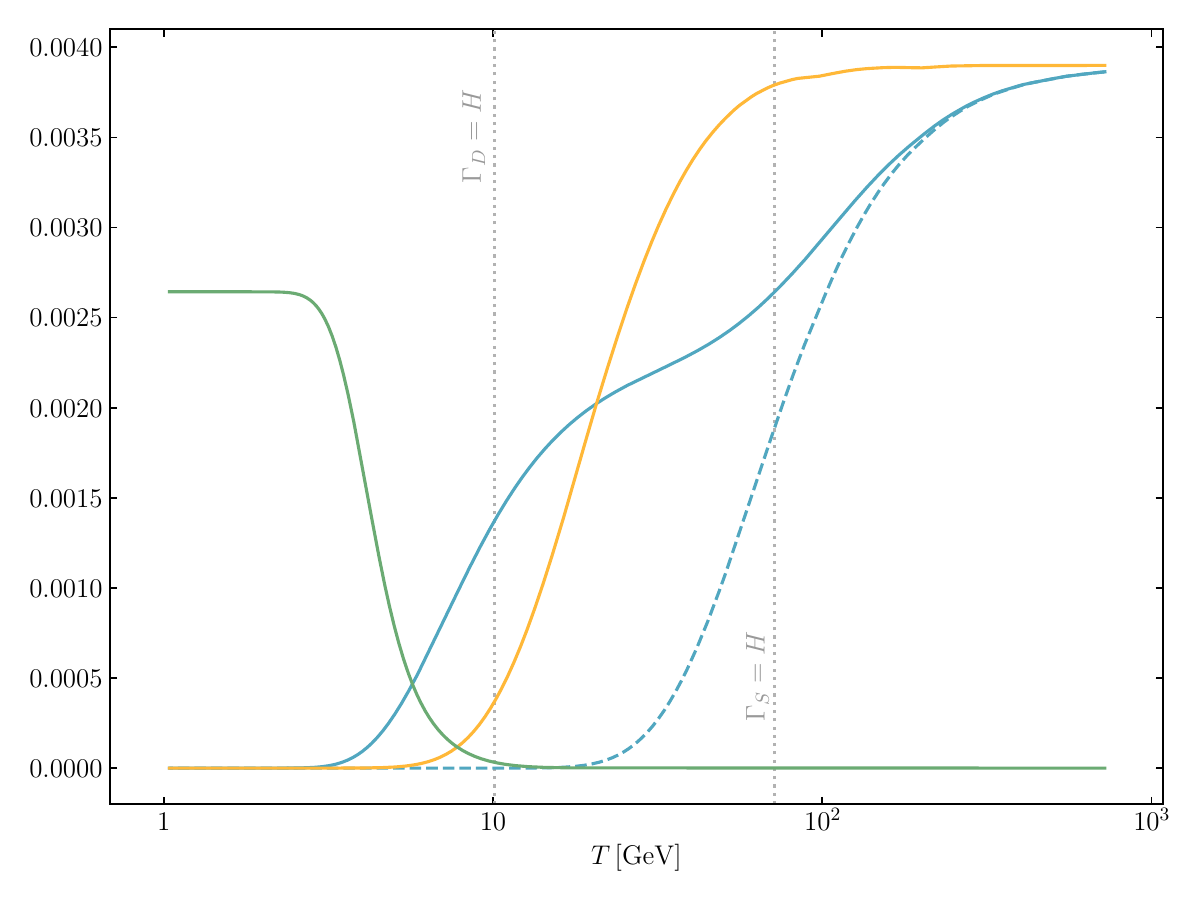}
\caption{\label{fig:evolution}%
    Examples of cosmological evolution described by \eqrefRange{Y1evol}{YdelB_evol}, assuming radiation domination and negligible entropy production by the decaying fermions.  For simplicity, we couple $\psi_{1,2}$ to only one combination of quark flavors.  In both examples, we take $x=0.3$, $m_2=50\GeV$, $\kappa_1=3\times10^{-4}$, $\kappa_2=e^{i\pi/3}$, and $\lambda=1$.  The left plot considers a weaker coupling to quarks ($M=50\TeV$), while the right plot considers a stronger coupling ($M=9.25\TeV$).  The blue and orange curves denote the abundances of $\psi_{1,2}$, respectively, with the dashed blue curve indicating the equilibrium abundance of $\psi_1$.  The green curve shows the (rescaled) baryon asymmetry.  The legend in the left panel applies to both.  The temperatures at which $\psi_1$ decouples and decays are shown as dotted grey lines.  In the left plot, $\psi_1$ decouples before becoming non-relativistic.  As a result, it retains its relativistic abundance $Y_\eq^{(0)}$, and at a later time decays, generating a baryon asymmetry $Y_{\Delta B}=\epsilon Y_\eq^{(0)}$.  In the right plot, $\psi_1$ decouples shortly after becoming non-relativistic, and so its abundance gets slightly suppressed before it decays.}
\end{figure*}

We showed in the previous section how $\psi_1$ can decay preferentially into quarks rather than anti-quarks.  Now let us discuss the cosmology of our mechanism and show how this can lead to the observed baryon abundance.

In this section, we will track the abundances
\begin{equation}
    Y_X=\frac{n_X}s
\end{equation}
of various species $X$.  Here $n_X$ is the number density of a species $X$, and $s$ is the total entropy density of the universe.  At a temperature $T$, we denote the number density of $X$ in thermal equilibrium by $n_{X,\eq}(T)$ and the corresponding equilibrium abundance by $Y_{X,\eq}(T)$ [see \eqref{Yeq_def}].  In particular, we denote the abundance of a massless Weyl fermion in equilibrium by
\begin{equation}\label{eq:Yeq0}
    Y_\eq^{(0)}\equiv\frac{n_\eq^{(0)}}s=\frac{135\zeta(3)}{4\pi^4g_{*s}},
\end{equation}
where $g_{*s}$ is the effective number of relativistic degrees of freedom contributing to the entropy density of the SM bath.%
\footnote{\label{ftnt:entropy}%
Note that $g_{*s}$, and therefore also $Y_\eq^{(0)}$, is temperature-dependent.  For simplicity, we ignore the contributions of $\psi_{1,2}$ to $g_{*s}$ and $g_{*\rho}$.}

The relevant cosmological dynamics in this section will occur at temperatures $T\ll M$.  The interactions of $\psi_{1,2}$ are then mediated by higher-dimensional operators, as in \eqref{lagrangian_ir}, and so we expect them to be most relevant at early times.  In other words, at sufficiently high temperatures, $\psi_1$ will be in thermal equilibrium with the SM bath and have the relativistic thermal abundance $Y_1=Y_\eq^{(0)}$.  As the universe cools, it will decouple from the bath and become non-relativistic; the order of these events depends on the parameters.  If $\psi_1$ decouples before becoming non-relativistic (and subsequent washout and entropy production by $\psi_{1,2}$ are negligible; see \appref{cosmo_evol}), then the entire relativistic abundance of $\psi_1$ will decay asymmetrically into baryons, giving a final baryon asymmetry $Y_{\Delta B}\equiv Y_B-Y_{\bar B}=\epsilon Y_\eq^{(0)}$.%
%
\footnote{Here $Y_\eq^{(0)}$ is evaluated at decoupling; the decoupled yield remains constant under subsequent adiabatic expansion even when the bath degrees of freedom change.}
If, however, $\psi_1$ becomes non-relativistic before decoupling, then any net baryon abundance which is generated before the decoupling will be washed out.  The final baryon abundance will instead be roughly $Y_{\Delta B}\sim\epsilon Y_{1,\eq}(T_*)$, where $T_*$ is the approximate temperature where $\psi_1$ decouples.

It is clear that it is preferable for $\psi_1$ to decouple earlier.  On the other hand, stronger couplings are also preferred in order to enhance $\epsilon$.  Naively, this tension limits the amount of baryon asymmetry that this mechanism can generate.  However, note that the processes which couple $\psi_1$ to the SM bath are primarily controlled by the couplings $\vec\kappa_1$ [see \eqrefRange{GSB}{GS0}].  Meanwhile the dependence on $|\vec\kappa_1|$ in \eqref{eps2} cancels out.  This implies that we can achieve both an early decoupling temperature and large decay asymmetry by taking $\vec\kappa_1$ small, but $\vec\kappa_2$ and $\lambda$ large!

Here we outline our cosmological treatment, which reproduces the above expectations.  For a full derivation and details, see \appref{cosmo_evol}.  In addition to the decay processes mentioned in the previous section, there are a number of relevant scattering processes which $\psi_1$ can undergo.  For instance, it can undergo a baryon-violating scattering with quarks $\psi_1\bar q\rightarrow qq$ (where $q\in\{u,d\}$), whose rate we denote by $\GSB$.  In principle, as with the baryon-violating decays, there may be a loop-level asymmetry between this process and its CP-conjugate process $\psi_1q\rightarrow\bar q\bar q$, whose rate we denote by $\GSBB$.  Any baryon asymmetry generated by these asymmetric scatterings would ultimately be washed out by subsequent scatterings involving $\psi_2$, so we will treat all scattering processes as CP-symmetric.%
\footnote{If $\kappa_1\sim\kappa_2$, this may not be true, as $\psi_2$ may decouple around the time when asymmetric scatterings of $\psi_1$ are generating a baryon asymmetry.  In this case, the final baryon asymmetry may actually be dominantly produced by asymmetric scatterings, as opposed to decays~\cite{Claudson_1984,Baldes_2014}.}

At high temperatures $T\gg m_1,m_2$,%
\footnote{In general, the scattering rate is only relevant at temperatures $T\gtrsim m_1,m_2$.  This is because either scatterings become inefficient long before $\psi_{1,2}$ become non-relativistic, or they significantly suppress the abundances of $\psi_{1,2}$ at temperatures $T\lesssim m_1,m_2$.  In either case, they are no longer relevant at low temperatures $T\ll m_1,m_2$.}
these processes have the rate
\begin{equation}\label{eq:GSB}
    \GSB=\GSBB=\frac{45\zeta(3)|\vec\kappa_1|^2\Tr[\lambda^\dagger\lambda]T^5}{32\pi^3M^4}.
\end{equation}
The fermion $\psi_2$ can undergo similar scattering processes, which we denote by $\GSB^{(2)}=\GSBB^{(2)}$.  On the other hand, $\psi_1$ can also undergo a baryon-conserving scattering process $\psi_1 u\rightarrow\psi_2 u$.%
\footnote{For simplicity, we neglect the baryon-conserving process $\psi_1\psi_2\rightarrow u\bar u$.  At high temperatures, the rate of this process will be the same as \eqref{GS0} up to $\mathcal O(1)$ factors.  At low temperatures after the $\psi_2$ particles have decayed, it will be irrelevant.}
For $T\gg m_1,m_2$, the rate for this process (or its CP-conjugate process) is
\begin{equation}\label{eq:GS0}
    \GSO=\frac{9\zeta(3)|\vec\kappa_1|^2|\vec\kappa_2|^2T^5}{8\pi^3M^4}.
\end{equation}

Now that we have enumerated all the relevant decay and scattering processes,%
\footnote{In \appref{cosmo_evol}, we also consider one more baryon-violating scattering process: $udd\rightarrow\bar u\bar d\bar d$ through an off-shell $\psi_2$.  As this process does not require on-shell $\psi_{1,2}$ particles, the number of such scatterings does not get exponentially suppressed at late times.  Nevertheless, we find that they are inefficient in washing out the baryon abundance, so we omit them in the main text.}
we can discuss how the relevant abundances evolve.  In \appref{cosmo_evol}, we derive the evolution equation for $Y_1$,
\begin{align}\label{eq:Y1evol}
    \dot Y_1&=-2(\GDB+\GSB)(Y_1-Y_{1,\eq})\nl
    \quad-(\GDO+2\GSO)\left(Y_1-\frac{Y_2}{Y_{2,\eq}}Y_{1,\eq}\right),
\end{align}
where a dot represents a time derivative.  Whenever $Y_1$ differs from its equilibrium value $Y_{1,\eq}$, the decay and scattering processes discussed above (in combination with their inverse processes) will drive $Y_1$ towards $Y_{1,\eq}$.  Note that because the baryon-conserving processes (represented by $\GDO$ and $\GSO$) involve $\psi_2$ particles, the number of inverse baryon-conserving processes which occur depends on $Y_2$.%
\footnote{We assume that $Y_B\approx Y_{\bar B}\approx Y_{B,\eq}$, so the number of inverse processes for $\GDB$ and $\GSB$ is fixed.}
A similar evolution equation can be derived for $Y_2$,
\begin{align}\label{eq:Y2evol}
    \dot Y_2&=-2\left(\GDB^{(2)}+\GSB^{(2)}\right)(Y_2-Y_{2,\eq})\nl
    \quad+(\GDO+2\GSO)\left(Y_1-\frac{Y_2}{Y_{2,\eq}}Y_{1,\eq}\right),
\end{align}
where $\GDB^{(2)}$ represents the decay rate of $\psi_2$ to quarks.  The second line of \eqref{Y2evol} is simply the opposite of the second line of \eqref{Y1evol} since the baryon-conserving processes change $\psi_1$ into $\psi_2$ or vice versa.  Finally, the evolution of the baryon asymmetry $Y_{\Delta B}$ is given by%
\footnote{Note that, if the baryon asymmetry is generated above the EW phase transition, then EW sphalerons may transfer some of the baryon asymmetry into a lepton asymmetry.  This is not an effect which we account for, but it may make an $\mathcal O(1)$ difference in the lower branches of the contours in \figref[s]{parameter} and \ref{fig:parameter_flavors}, where the asymmetry is generated at higher temperatures. This effect cannot erase the asymmetry entirely, as our mechanism explicitly generates nonzero $B-L$.}
\newpage
\begin{widetext}
\begin{equation}\label{eq:YdelB_evol}
    \dot Y_{\Delta B}=\Gamma_{D,\Delta B}(Y_1-Y_{1,\eq})-\left(3\Gamma_{D,B}Y_{1,\eq}+3\Gamma_{D,B}^{(2)}Y_{2,\eq}+\Gamma_{S,B}(Y_1+2Y_{1,\eq})+\Gamma_{S,B}^{(2)}(Y_2+2Y_{2,\eq})\right)\frac{Y_{\Delta B}}{Y_{B,\eq}}.
\end{equation}
\end{widetext}
The first term demonstrates that the baryon asymmetry is generated by out-of-equilibrium decays of $\psi_1$, while the rest of the expression demonstrates that baryon-violating decay and scattering processes can wash out the baryon asymmetry.  Importantly, these washout processes become suppressed when the abundances $Y_{1,2}$ and their equilibrium values decay.

The evolutions of $Y_1,Y_2,Y_{\Delta B}$ in \eqrefRange{Y1evol}{YdelB_evol} are more usefully expressed in terms of temperature $T$.  This can be done through a change of variables
\begin{equation}\label{eq:change}
    \frac d{dt}=H\frac d{d(\log a)}=-\frac H{1+\frac13\frac{d(\log g_{*s})}{d(\log T)}}\frac d{d(\log T)},
\end{equation}
where $a(t)$ is the scale factor and $H=\dot a/a$ is the Hubble constant.  This change of variables assumes entropy conservation, with $s=(2\pi^2/45)g_{*s}T^3$.

The change of variables in \eqref{change} makes it clear that all rates appearing in \eqrefRange{Y1evol}{YdelB_evol} should be compared to Hubble, {\em i.e.} at a given temperature, processes with rates comparable to or larger than $H$ can affect the abundances efficiently.  In radiation domination, $H\sim T^2/\Mpl$, where $\Mpl=2.4\times10^{18}\GeV$ is the reduced Planck mass.  Comparing to \eqrefRange{GSB}{GS0}, we see that scatterings will be relevant at sufficiently high $T$, and so $\psi_{1,2}$ will always begin in equilibrium (so long as the reheat temperature is high enough).

In \figref{evolution}, we show two example behaviors of the system described by \eqrefRange{Y1evol}{YdelB_evol}.  In both cases, we couple $\psi_{1,2}$ to only a single choice of quark flavors, and we initialize the system with all quantities in equilibrium
\begin{align}\label{eq:Y1init}
    Y_1(T_0)&=Y_{1,\eq}(T_0)\approx Y_\eq^{(0)},\\
    Y_2(T_0)&=Y_{2,\eq}(T_0)\approx Y_\eq^{(0)},\\
    Y_{\Delta B}(T_0)&=0
\label{eq:YdelB_init}\end{align}
at some high temperature $T_0\ll M$ where scattering processes are efficient.  Blue, orange, and green curves show the abundances $Y_1,Y_2,Y_{\Delta B}$, respectively.  Meanwhile, the dotted grey lines show the temperatures at which the total $\psi_1$ scattering and decay rates
\begin{align}
    \Gamma_S&=2\Gamma_{S,B}+2\Gamma_{S,0},\\
    \Gamma_D&=2\Gamma_{D,B}+\Gamma_{D,0}
\end{align}
equal the Hubble constant $H$.  Decay processes are relevant to the left of the $\Gamma_D=H$ line, while scattering processes are relevant to the right of the $\Gamma_S=H$ line.

The two cases shown in \figref{evolution} both produce the observed baryon asymmetry.  They take identical values for $m_1,m_2,\kappa_1,\kappa_2,\lambda$.  Note that, as mentioned earlier, we require $\kappa_1\ll\kappa_2,\lambda$ to achieve the correct asymmetry.  The two cases, however, differ in their choice of interaction scale $M$.  In the case shown in the left panel, $\psi_1$ decouples before becoming non-relativistic, and so it retains the relativistic abundance $Y_\eq^{(0)}$ until it decays.  It therefore generates a baryon asymmetry $Y_{\Delta B}=\epsilon Y_\eq^{(0)}$.  Note that, at the time of decay, all scattering processes are inefficient, and the equilibrium abundances of $\psi_{1,2}$ are suppressed, so this baryon abundance does not get washed out.  In the case shown in the right panel, $\psi_1$ decouples shortly after becoming non-relativistic, and so its abundance is suppressed by the time it decays.  Moreover, baryon-violating scatterings and decays of $\psi_2$ act to wash out the baryon abundance.  Both of these effects result in a final baryon asymmetry $Y_{\Delta B}<\epsilon Y_\eq^{(0)}$.  The suppression is compensated by the larger decay asymmetry at smaller $M$, which is why both panels reach the same observed value. 

\begin{figure}[t]
\includegraphics[width=0.99\columnwidth]{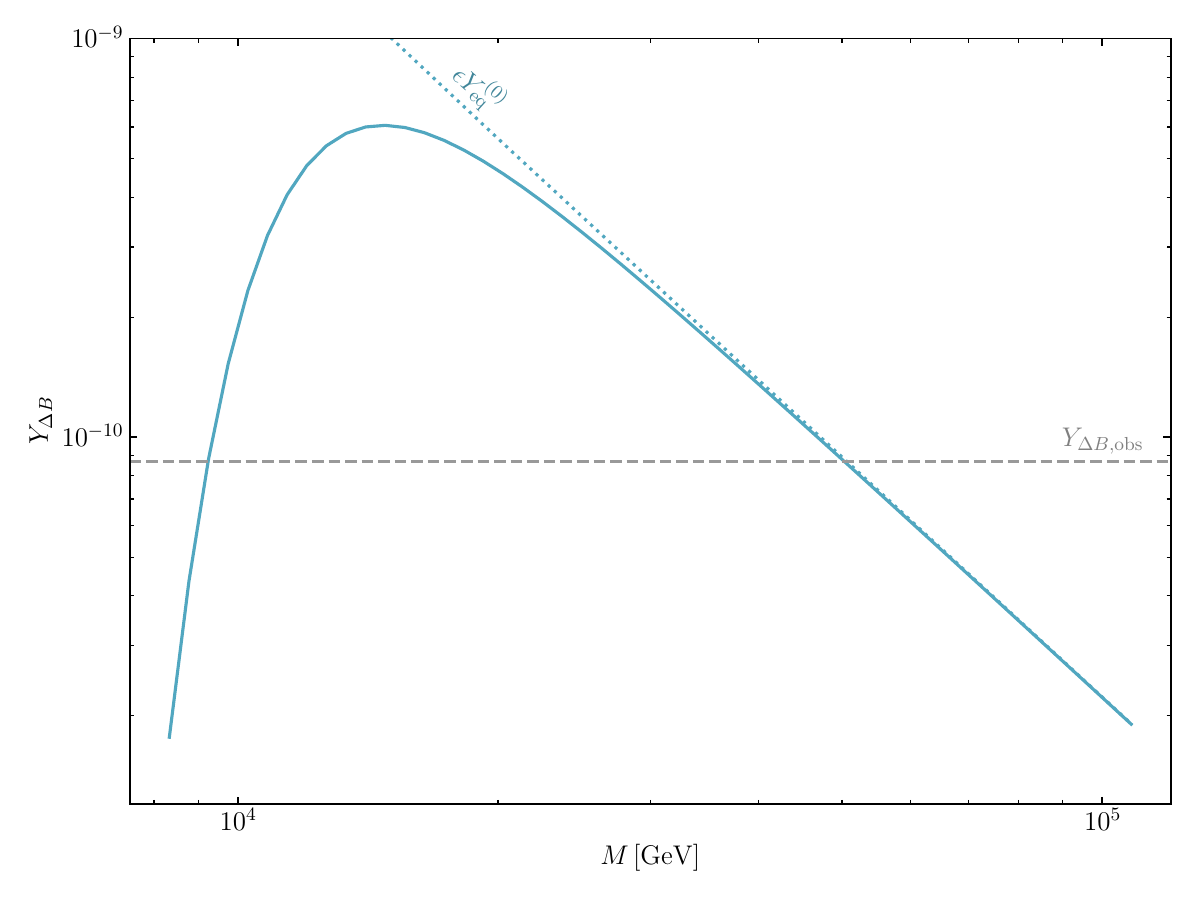}
\caption{\label{fig:yield}%
    Final baryon asymmetry as a function of mediator mass $M$.  We use the same values for all other model parameters as in \figref{evolution}.  The grey dashed line shows the observed baryon asymmetry, which is achieved for two different values of $M$ (the values used in \figref{evolution}).  At high $M$, $\psi_1$ decouples before becoming non-relativistic, and so the final baryon asymmetry is well approximated by $\epsilon Y_\eq^{(0)}$, denoted by the dotted blue line.  At low $M$, the final baryon asymmetry is exponentially suppressed relative to this approximation.}
\end{figure}

It is clear from these two examples that the final baryon asymmetry will be non-monotonic in $M$, that is, both high and low $M$ can produce the correct baryon asymmetry.  This is demonstrated in \figref{yield}.   For large $M$, where $\psi_1$ decouples before becoming non-relativistic, the baryon asymmetry is well approximated by $\epsilon Y_\eq^{(0)}$ (shown by the dotted blue line).  For smaller $M$, it becomes exponentially suppressed relative to this expectation.  This is because the abundance of $\psi_1$ at the time of decay is $Y_{1,\eq}(T_*)$, which is exponentially sensitive to the decoupling temperature $T_*$.%
\footnote{In our scenario, decoupling occurs when scattering is no longer efficient.  Because \eqrefRange{GSB}{GS0} depend polynomially on $T$, then $T_*$ depends polynomially on the model parameters.  By contrast, in leptogenesis, decoupling is determined not by the efficiency of scatterings, but rather by the efficiency of inverse decays, which become exponentially suppressed at temperatures below the RHN mass.  As a result, $T_*$ is logarithmically sensitive to the model parameters, and so the final abundance depends polynomially, rather than exponentially, on them.}

In \figref[s]{parameter} and \ref{fig:parameter_flavors}, we show contours in the $m_2$-$M$ plane where the correct baryon asymmetry is achieved.  Within the massless-quark approximation and for identical couplings, the abundance equations are flavor independent, so the same baryogenesis contours are shown in all three plots.  In each plot, we show three contours which use different choices for $\kappa_1$.  Earlier in this section, we discussed how smaller $\kappa_1$ allows for more efficient baryogenesis.  This fact is demonstrated in \figref[s]{parameter} and \ref{fig:parameter_flavors}, as the contours with smaller $\kappa_1$ extend to lower scales.  Each contour exhibits an upper and a lower branch, corresponding to the high- and low-$M$ limits in \figref{yield}.  Note that the upper branch is independent of $\kappa_1$ because $Y_{\Delta B}=\epsilon Y_\eq^{(0)}$ in this branch, and the dependence on $\kappa_1$ in \eqref{eps2} cancels out.

\section{Phenomenology}
\label{sec:pheno}

\begin{figure*}[t]
\includegraphics[width=0.99\textwidth]{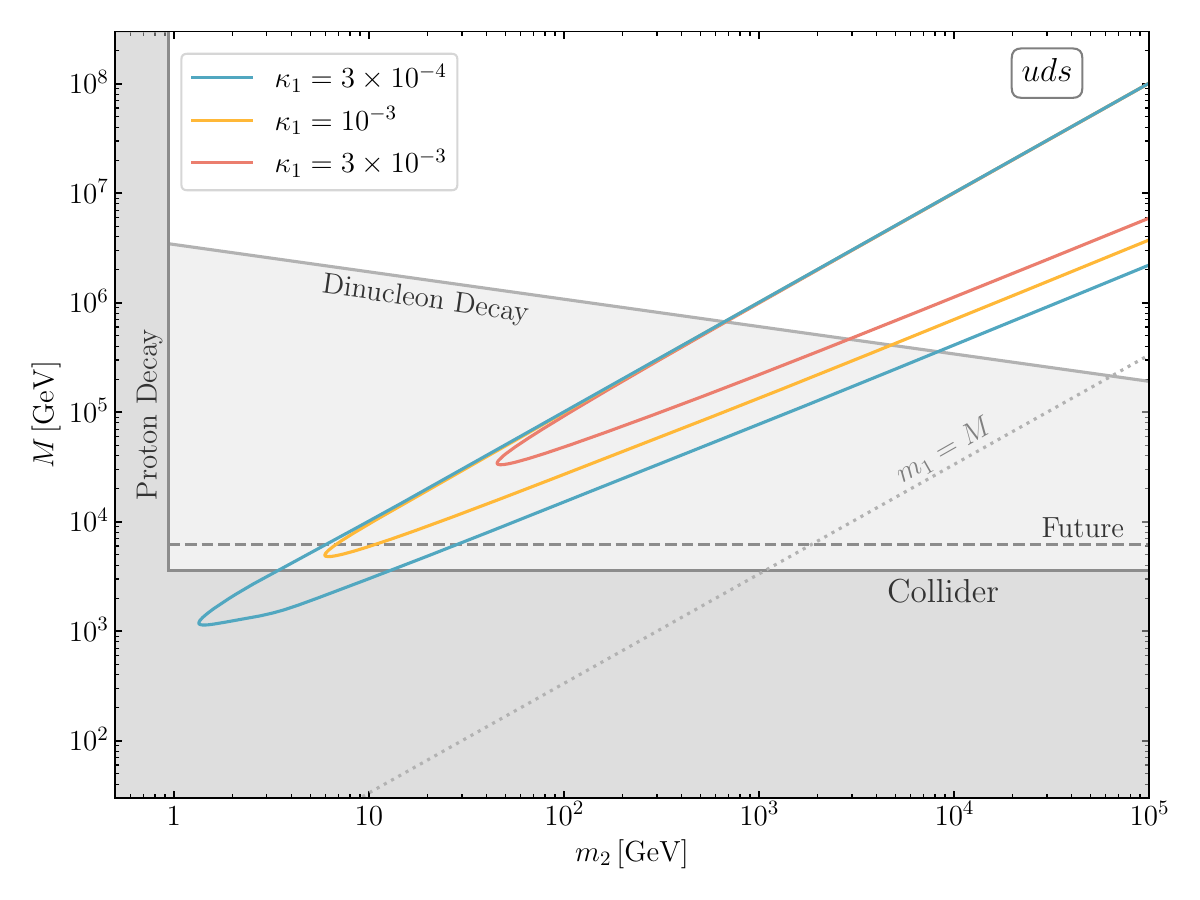}
\caption{\label{fig:parameter}%
    Plot of $m_2$-$M$ parameter space, in the case where $\psi_{1,2}$ couple only to quarks $uds$.  Colored curves show the values of $m_2$ and $M$ which generate the observed baryon asymmetry, for different values of $\kappa_1$.  For all other parameters, we use the same values of $x$, $\kappa_2$, and $\lambda$ as in \figref[s]{evolution} and \ref{fig:yield}.  Lower values of $\kappa_1$ access lower scale regions of parameter space.  The upper branches of the contours overlap because at large $M$, the final baryon asymmetry is given by $\epsilon Y_\eq^{(0)}$ (see \figref{yield}), which is independent of $\kappa_1$.  Grey regions show the phenomenological bounds discussed in \secref{pheno}.  The adopted proton-stability cut restricts $m_2$, while the displayed dijet-search interpretation restricts $M$~\cite{Angelopoulos_1987,CMS_dijet}.   The dashed grey line indicates how this dijet cut will improve with higher luminosity. Collider signatures for other mass ratios and couplings are summarized in \tabref{pheno_map}.  The dinucleon decay $p^+p^+\rightarrow K^+K^+$ sets a significant constraint on this flavor combination~\cite{Goity_1994,Litos_2014}.  Below the dotted grey line, $m_1>M$ and the IR description in \eqref{lagrangian_ir} is invalid.
    }
\end{figure*}

\begin{figure*}[t]
\includegraphics[width=0.49\textwidth]{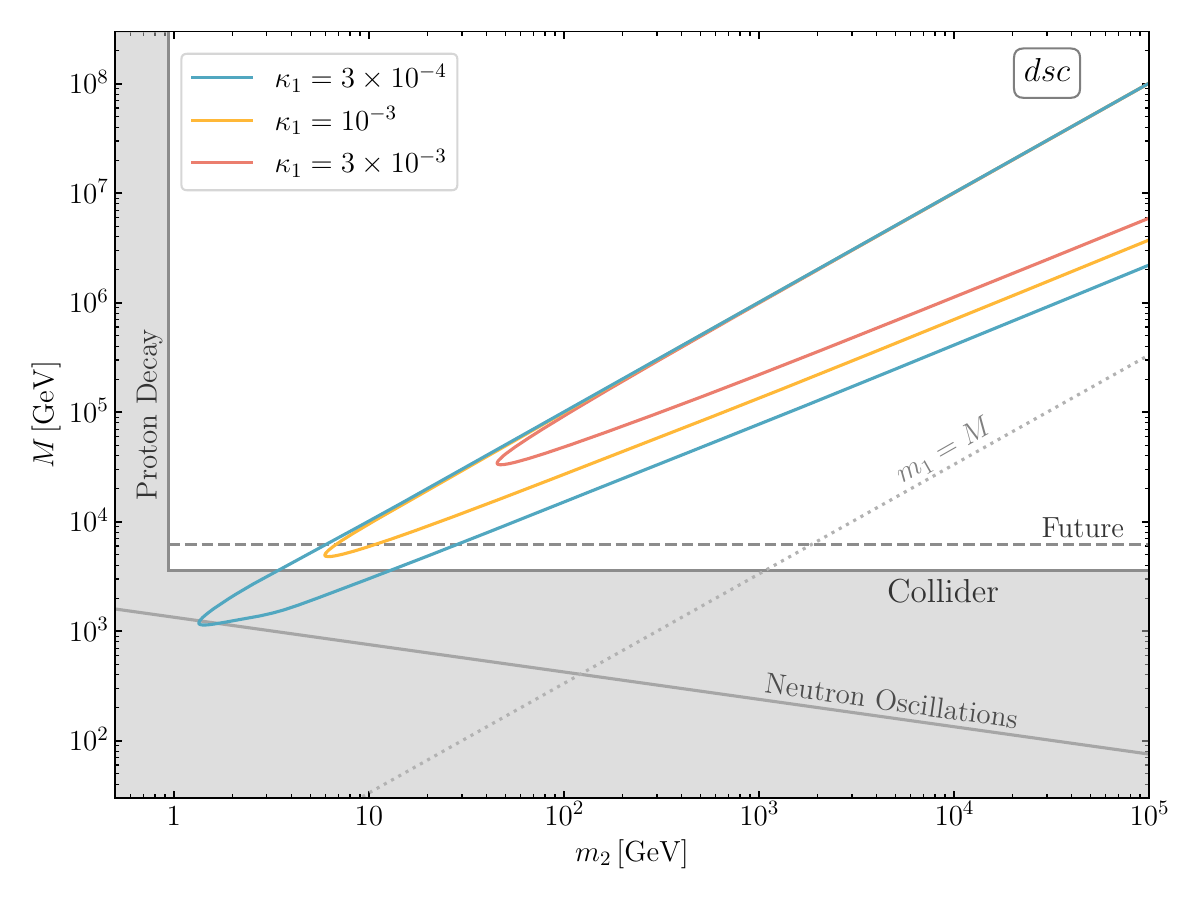}
\includegraphics[width=0.49\textwidth]{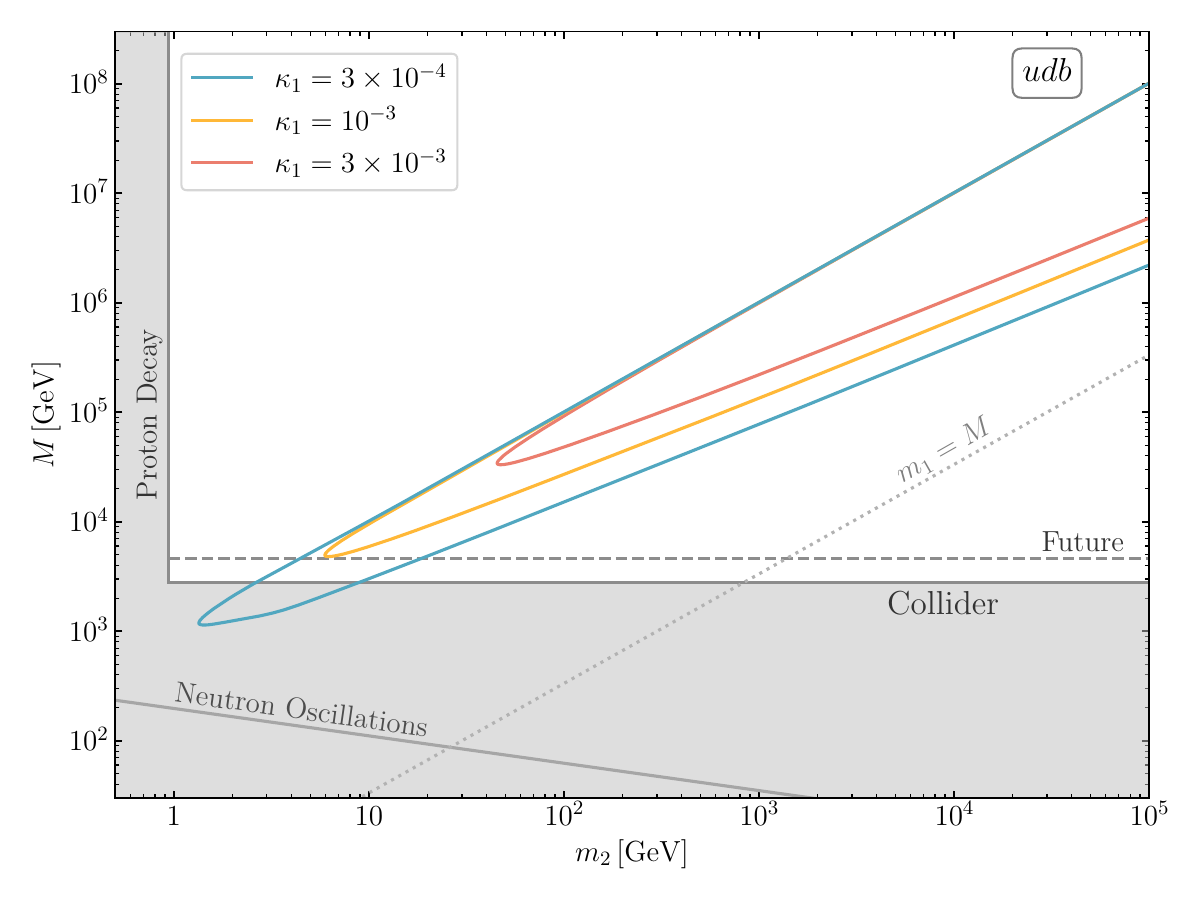}
\caption{\label{fig:parameter_flavors}%
    Same as \figref{parameter}, but in the cases where $\psi_{1,2}$ couple to $dsc$ (left) or $udb$ (right).  The colored contours do not depend on quark flavor, and so are the same as in \figref{parameter}, but the constraints differ.  Note that all contours are calculated assuming the quarks are massless; the low-mass continuations require finite-quark-mass and hadronic corrections.  In both cases, dinucleon decay constraints are significantly weakened.  We instead show neutron oscillation constraints~\cite{Abe_2015,Aitken_2017}, which are stronger, but still subdominant to collider constraints. The collider opportunities beyond these benchmarks are summarized in \tabref{pheno_map}.}
\end{figure*}

In this section, we discuss phenomenological constraints on our model.  In the massless-quark approximation, our discussion in the previous two sections was insensitive to the particular flavor of SM quarks to which $\psi_{1,2}$ couple.  The observable signatures of this model will, however, depend strongly on the flavors of the quarks.  In \figref{parameter}, we overlay the contours where the observed baryon asymmetry is achieved onto constraints in the case where $\psi_{1,2}$ couple only to the flavor combination $uds$.  In this case, much of the low-scale parameter space is already constrained.  However, in \figref{parameter_flavors}, we show the same contours overlaid onto constraints in the $dsc$ and $udb$ cases, where the parameter space is much more open under the displayed constraints.

Let us outline the various constraints appearing in \figref[s]{parameter} and \ref{fig:parameter_flavors}.  For all flavor choices, we impose $m_2>m_p$ as a proton-stability cut.  If $\psi_2$ is sufficiently light, the proton can decay via $p^+\rightarrow\psi_2e^+\nu_e$ through insertions of flavor-changing weak interactions.  SNO+ constrains invisible nucleon-decay lifetimes at the level of $10^{30}$\,yr~\cite{SNO_2022}.  We adopt this conservative kinematic threshold without attempting a flavor-dependent nucleon-decay calculation.

Collider searches can probe both the colored mediator $\phi$ and lighter fermion $\psi_2$.  The relevant phenomenology varies significantly depending on the choice of model parameters.  The mediator can be produced singly through its coupling $\lambda$ to quarks, or as a $\phi\phi^*$ pair through QCD interactions.  When $\lambda=\mathcal O(1)$, single production typically dominates, while QCD pair production remains available at smaller couplings.  Each on-shell $\phi$ can decay either directly to two jets or to $q\psi_2$, followed by $\psi_2\to qqq$ or its conjugate.  The relative sizes of $|\lambda|$ and $|\kappa_2|$ determine these branching fractions, while the boost and lifetime of $\psi_2$ determine whether its decay gives resolved jets, merged jets, a displaced hadronic system, or missing transverse momentum.  The opportunities are summarized in \tabref{pheno_map}.  Searches for several of these signatures have been performed~\cite{ATLAS:2019fgd,CMS_dijet,CMS_dijetpairs,CMS:2023tep}.  Additional QCD radiation in the dijet channel can also probe the mediator's color representation~\cite{Han:2023djl}.  Displaced hadronic decays can be probed with vertex reconstruction~\cite{Cui:2014twa,Liu:2015bma,Liu:2020vur} and precision timing~\cite{Liu:2018wte}; see \citeR{Alimena:2019zri} for a broader review of long-lived-particle searches relevant for this regime.

The small coupling $\kappa_1$ controls the decoupling and late decay of the baryogenic parent $\psi_1$, whereas the leading collider signatures involve $\lambda$ and $\kappa_2$.  The magnitude of $\kappa_1$ cancels from the decay asymmetry in \eqref{eps2}, allowing slow parent decay together with appreciable collider couplings.  Changing $\lambda$, $\kappa_2$, or $x=m_2/m_1$ also changes the CP asymmetry and washout.  Thus \figref[s]{parameter} and \ref{fig:parameter_flavors} show particular cosmological slices; their hierarchical masses also motivate boosted or displaced $\psi_2$ searches.

For the benchmarks in \figref[s]{parameter} and \ref{fig:parameter_flavors}, $|\kappa_2|=|\lambda|=1$ and effective baryogenesis occurs for $m_2\ll M$.  The dominant collider process is single production of $\phi$ followed by its decay to two jets.  We estimate the resulting constraints using the leading-order scalar production rate~\cite{Han:2010rf} and the CMS observed narrow-$qq$ dijet limits~\cite{CMS_dijet}.  Accounting for ${\rm Br}(\phi\to jj)\simeq2/3$, we obtain approximate mass bounds of $M>3.6\TeV$ for a coupling to $ds$ and $M>2.8\TeV$ for $db$.  Scaling the observed limit curve to $3\,{\rm ab}^{-1}$ at $14\TeV$ gives illustrative future reaches of $6.2$ and $4.6\TeV$, respectively.\footnote{We compare $\sigma(pp\to\phi)\,{\rm Br}(\phi\to jj)\,A_{jj}$ with the CMS limit, using leading-order parton luminosities from NNPDF2.3~\cite{Ball:2013hta} at $\mu_F=M$ and the scalar angular acceptance $A_{jj}\simeq\tanh(0.55)\simeq0.50$.  For the projection, we evaluate the signal at $14\TeV$ using fits to the parton luminosities and rescale the observed limit by approximately $0.26$, assuming statistics-dominated sensitivity and a fixed background energy-scaling factor of $1.41$ estimated from the $qg$ luminosity.}  We show these current and projected constraints in \figref[s]{parameter} and \ref{fig:parameter_flavors}.

Finally, there are constraints from off-shell processes mediated by $\psi_2$.  The most notable signatures of this model are baryon-violating processes, arising from the second term in \eqref{lagrangian_ir}.  If $\psi_2$ is an intermediate particle in such a process, then two insertions are required, and so only $\Delta B=2$ processes, such as neutron oscillations or dinucleon decay,%
\footnote{\label{ftnt:b2_processes}%
Dinucleon decay is the annihilation of two nucleons inside a nucleus.  Neutron oscillations can also occur inside a nucleus.  In this case, a neutron oscillates into an anti-neutron, which subsequently annihilates with another nucleon, leading to a signature similar to dinucleon decay.  The key distinction is that dinucleon decay requires the wavefunctions of the nucleons to overlap, and so is sensitive to nuclear properties, such as the matter density [see \eqref{dinucleon}].  When dinucleon decay and neutron oscillations are equally suppressed by weak interaction insertions, we expect constraints from neutron oscillations to be stronger.}
are possible.  Because $\psi_2$ cannot couple directly to $udd$ (due to the antisymmetry of $\lambda_{ij}$), then neutron oscillations are only possible with the addition of flavor-changing weak interactions.  On the other hand, in the case where $\psi_2$ couples to $uds$, dinucleon decays, such as $p^+p^+\rightarrow K^+K^+$, can be achieved without weak interactions.  The rate of this decay is given by~\cite{Goity_1994} (see also \citeR[s]{BasiBeneito:2025mfq,BasiBeneito:2026feb})
\begin{equation}\label{eq:dinucleon}
    \Gamma_{pp,uds}=\frac{|D_{2,u,ds}|^4\rho_N\Lambda_\mathrm{QCD}^{10}}{32\pi m_p^2m_2^2M^8},
\end{equation}
where $\Lambda_\mathrm{QCD}\sim200\,\mathrm{MeV}$ is the scale of QCD and $\rho_N\sim0.25\,\mathrm{fm}^{-3}$ is the nuclear matter density.  Super-Kamiokande constrains the partial lifetime of $p^+p^+\rightarrow K^+K^+$ to $\tau_{pp}=\Gamma_{pp}^{-1}>1.7\times10^{32}$ years~\cite{Litos_2014}.  The resulting constraint on $m_2$ and $M$ is shown in \figref{parameter}.

If $\psi_2$ couples to quark combinations other than $uds$, then both neutron oscillations and dinucleon decay require the inclusion of weak interactions (with neutron oscillations being the stronger constraint; see footnote~\ref{ftnt:b2_processes}).  In the $dsc$ and $udb$ cases, the $n$-$\bar n$ transition amplitude is given by~\cite{Aitken_2017}
\begin{align}
    \delta_{nn,dsc}&=C_{nn}\frac{|D_{2,c,ds}|^2}{m_2M^4}\cdot\left(|V_{us}||V_{cd}|\frac{G_F}{\sqrt2}\frac{4\pi f_\pi^3}{m_c}\right)^2,\\
    \delta_{nn,udb}&=C_{nn}\frac{|D_{2,u,db}|^2}{m_2M^4}\cdot\left(|V_{ud}||V_{ub}|\frac{G_F}{\sqrt2}\frac{4\pi f_\pi^3}{m_b}\right)^2,
\end{align}
respectively, where $C_{nn}\sim5.6\times10^{-4}\,\mathrm{GeV}^6$~\cite{Buchoff_2016}.  Super-Kamiokande constrains $\delta_{nn}<1.9\times10^{-33}\,\mathrm{GeV}$~\cite{Abe_2015}.  We use this bound together with the hadronic matrix elements of \citeR{Buchoff_2016} directly; as the resulting constraints in the $m_2$-$M$ parameter space are subdominant to the collider constraints, we do not attempt a refined nuclear conversion or use a more recent data set.  We show these constraints as lighter grey lines in \figref{parameter_flavors}.

Modest improvements for the dinucleon decays are expected from the DUNE experiment~\cite{DUNE:2020fgq}, where charged kaon tracks and decay vertices can be explicitly resolved. This is in contrast with the Super-Kamiokande searches, where charged kaon tracks are below the Cherenkov threshold.  Moreover, the development of the hybrid, Cherenkov-plus-scintillation technology may result in a new large mass experiment THEIA~\cite{Theia:2019non}, which can improve sensitivities to effective lifetimes by more than one order of magnitude.

\begin{table*}[t]
\centering
\small
\setlength{\tabcolsep}{4pt}
\renewcommand{\arraystretch}{1.18}
\begin{tabular*}{\textwidth}{@{\extracolsep{\fill}}p{0.22\textwidth}|p{0.35\textwidth}|p{0.35\textwidth}}
\multicolumn{3}{c}{Production channels}\\\hline\hline
Production or probe & Relevant parameters & Observable signature\\\hline
$pp\to\phi\to jj$ & Accessible $M$, appreciable $|\lambda|$, and direct-dijet branching fraction & Single dijet resonance\\[4pt]
$pp\to\phi\to q\psi_2$ & $|\kappa_2|/|\lambda|$ controls branching; $m_2/M$ controls boost & Recoil jet and a hadronic decay of $\psi_2$; parent mass $M$\\[4pt]
$pp\to q\psi_2$ (via off-shell $\phi$) & Production scales as $|\lambda\kappa_2|^2/M^4$ in the contact limit & Hadronic resonance at $m_2$ plus a recoil jet; no on-shell parent peak\\[4pt]
$pp\to\phi\phi^*$ (via QCD) & $M$ and color representation set QCD rate; couplings set decays & Paired dijets, a dijet plus a cascade, or two cascades\\[4pt]
Virtual $\phi,\psi_2$ exchange & $|\lambda\kappa_2|^2/(M^4m_2)$ and quark flavors & Dinucleon decay or neutron--antineutron oscillation\\\hline\hline
\end{tabular*}\\[2mm]
\begin{tabular*}{\textwidth}{@{\extracolsep{\fill}}p{0.22\textwidth}|p{0.35\textwidth}|p{0.35\textwidth}}
\multicolumn{3}{c}{Lifetime regimes for $\psi_2$}\\\hline\hline
Decay regime & Low boost & High boost\\\hline
Prompt & Resolved trijet resonance when the jets pass the selection & Partly merged jets or one hadronic jet with three-prong substructure\\[4pt]
Displaced & Displaced multijet system from a common decay vertex & Displaced hadronic jet\\[4pt]
Detector escape & Missing transverse momentum with production-side jets & Missing transverse momentum with production-side jets\\\hline\hline
\end{tabular*}
\caption{\label{tab:pheno_map}Phenomenological regimes of the baryon-portal model.  The lower block applies to all channels in the upper block that produce $\psi_2$, including each daughter in pair-production events.  The signatures depend jointly on the boost and lifetime of $\psi_2$ and need not be mutually exclusive.  Decays to the indicated quark flavors are assumed to be kinematically open.}
\end{table*}

\section{Discussion}
\label{sec:discussion}

In this work, we proposed a simple model for low-scale baryogenesis.  We introduce two SM-singlet Majorana fermions $\psi_{1,2}$ which couple to quarks via a heavy colored scalar mediator $\phi$.  At high energies, this model is described by the Lagrangian in \eqref{lagrangian_uv} [and/or \eqref{lagrangian_uv_2}], while at low energies it is described by \eqref{lagrangian_ir}. In that sense, the model is fairly minimal, and because it communicates the breaking of the fermion number directly to the baryon sector, it does not rely on EW sphaleron physics and can occur at temperatures as low as $\sim$GeV.

The heavier fermion $\psi_1$ decays preferentially to quarks over anti-quarks, through the interference of the tree- and loop-level diagrams shown in \figref{decay}.  Importantly, this requires both a relative weak phase between the couplings $\kappa_{1,i}$ and $\kappa_{2,i}$ and a relative strong phase between the tree- and loop-level diagrams.  \figref{decay} shows that the loop-level diagram has a nonzero imaginary part, since it can be cut to form two on-shell processes (if $m_1>m_2$), thereby satisfying the latter condition.  The resulting decay asymmetry is given by \eqrefRange{eps1}{eps2}.

At high temperatures, $\psi_1$ begins in equilibrium with abundance $Y_\eq^{(0)}$.  Eventually, it decouples and decays into quarks.  If decoupling occurs before $\psi_1$ becomes non-relativistic and subsequent washout and entropy production are negligible, its frozen abundance gives $Y_{\Delta B}=\epsilon Y_\eq^{(0)}$.  On the other hand, if $\psi_1$ remains coupled after becoming non-relativistic, its abundance at decoupling is reduced; residual washout can further suppress the final baryon asymmetry.

\figref[s]{parameter} and \ref{fig:parameter_flavors} show the contours in $m_2$-$M$ parameter space where the observed baryon abundance can be produced.  These contours exhibit both high-$M$ (early decoupling) and low-$M$ (late decoupling) branches.  \figref{parameter} compares these contours to phenomenological constraints in the case where $\psi_{1,2}$ couple only to the quarks $uds$.  Meanwhile, \figref{parameter_flavors} shows the constraints in the cases where $\psi_{1,2}$ couple to only $dsc$ or $udb$.  With a sufficient hierarchy between $\kappa_1$ and $\kappa_2,\lambda$, the calculated baryogenesis contours extend to $m_2\sim\GeV$.  Establishing viability at their low-mass ends requires accounting for finite-quark-mass and hadronic effects.

It is worth contrasting this model with hierarchical thermal leptogenesis to understand why we can achieve much lower masses $m$ for the Majorana fermions that decay.  As mentioned in \secref{introduction}, leptogenesis is constrained by the requirements that the baryon asymmetry must be produced before EW sphaleron freeze-out and that the neutrino masses generated by the seesaw mechanism must be small enough to be consistent with observations.  Baryon-portal mechanisms are free from these constraints.  In addition, our fermions couple through higher dimensional operators, which allow a different thermal history from the marginal Yukawa interactions in leptogenesis.

In the standard thermal leptogenesis scenario, the final baryon asymmetry can also be expressed as $Y_{\Delta B}=\epsilon Y_*$, where $Y_*$ is some effective RHN abundance that decays asymmetrically, including the sphaleron conversion factor.  At fixed Yukawa couplings and fixed non-resonant RHN mass ratios, the decay asymmetry $\epsilon$ does not depend on the overall RHN mass scale $m$.  In this parametric comparison, the mass dependence enters through $Y_*$.\footnote{This scaling comparison holds the Yukawa couplings fixed.  If the light-neutrino masses are instead held fixed through the seesaw relation, the maximal decay asymmetry in hierarchical thermal leptogenesis depends on the RHN mass scale~\cite{Davidson_2002}.}  Because the RHN couple to leptons through a marginal operator, their relativistic scattering rates scale as $\Gamma_S\sim T$ compared to $H\sim T^2/\Mpl$.  Their interactions therefore become more efficient relative to expansion as the universe cools, until the RHN become non-relativistic.  There are then two limiting cases.  If the couplings are weak and the initial RHN abundance is negligible, the RHN never come into equilibrium before decaying and so $Y_*\ll Y_\eq^{(0)}$.  If the couplings are strong, then the RHN are in equilibrium when they begin decaying.  In this case, inverse decays are also active and wash out the asymmetry until a temperature $T_*\lesssim m$ at which inverse decays become inefficient.  Parametrically, the surviving contribution then follows the suppressed abundance $Y_\eq(T_*)$. In either case, $Y_*$ receives a suppression depending on $m$.  As the only other scale relevant for cosmology is $\Mpl$, then the final baryon asymmetry is ultimately suppressed by (some power of) the ratio $m/\Mpl$.

By contrast, in our model, efficient baryogenesis often corresponds to the hierarchy $M\gg m_1,m_2$. In that case, $\psi_{1,2}$ effectively couple through higher dimensional operators.  This implies $\Gamma_S\sim T^5/M^4$ scaling, so that, for a sufficiently high reheating temperature, $\psi_{1,2}$ can be in equilibrium at early times and decouple at late times.  In particular, the weak coupling scenario where $\psi_1$ decouples before becoming non-relativistic allows for $Y_*=Y_\eq^{(0)}$.  In this regime, there is no additional suppression arising from the cosmological yield.  Instead, the suppression enters through $\epsilon$.  We see from \eqrefRange{eps1}{eps2} that the relevant mass ratio in our case is $m/M$, with $\epsilon\propto m^2/M^2$ at fixed couplings and $x$. As $M\ll\Mpl$, the mass suppression in our model is much less severe than in leptogenesis.

\citeR[s]{Claudson_1984,Cheung_2013,Cui_2013,Baldes_2014} all described very similar mechanisms to the one considered in this work, but focused on the case $\kappa_1\sim\kappa_2\sim\lambda$.  This presents the tension between choosing strong couplings which limit the departure from equilibrium or weak couplings which exhibit a small decay asymmetry.  Thus, they require $m_1,m_2\gtrsim\TeV$ to produce the observed baryon asymmetry.  We avoid this tension by allowing $\psi_1$ to be weakly coupled, while $\psi_2$ is strongly coupled, giving us access to lower-mass parameter space which may exhibit interesting experimental signatures.

The expected phenomenological consequences of this class of baryogenesis model are the $\Delta B=2$ transitions being searched for at sensitive underground neutrino experiments, such as Super-Kamiokande. While couplings of $\psi_{1,2}$ to $uds$ quarks are quite constrained via $NN \to KK$ dinucleon transitions, other flavor combinations, {\em e.g.} $dsc$ and $udb$ require an extra weak-interaction suppression at low energy and are far less restricted. For these combinations, collider probes start playing an important role.  

The collider signatures depend on the mediator branching fractions and on the boost and lifetime of $\psi_2$, as summarized in \tabref{pheno_map}.  A trijet resonance from $\psi_2\to qqq$ can complement direct dijet searches.  For on-shell mediator production at fixed nonzero $\kappa_2$ and sufficiently small $\lambda$, the direct dijet rate falls as $\lambda^4$ against $\lambda^2$ for the cascade.  The light-fermion region motivates merged-jet, displaced-vertex, and missing-momentum searches.  Dedicated searches across these regimes would probe the fermion portal beyond the fixed benchmarks shown here.

\acknowledgments

We thank Enrico Nardi for discussions that clarified some subtleties of leptogenesis.

IFAE is partially funded by the CERCA program of the Generalitat de Catalunya.  S.K. is supported by ERC grant ERC-2024-SYG 101167211 and is funded by the European Union.  Views and opinions expressed are however those of the author only and do not necessarily reflect those of the European Union or the European Research Council Executive Agency.  Neither the European Union nor the granting authority can be held responsible for them.

Fermilab is administered by Fermi Forward Discovery Group, LLC under Contract No. 89243024CSC000002 with the U.S. Department of Energy, Office of Science, Office of High Energy Physics.

The work of M.P. and Z.L. is supported in part by the U.S. Department of Energy under Grant No.~DE-SC0011842 at the University of Minnesota.  Z.L. is also supported by a Sloan Research Fellowship from the Alfred P. Sloan Foundation.

The code used for this research is made publicly available through Github~\cite{github} under CC-BY-NC-SA.

\clearpage
\def\bibsection{}
\bibliographystyle{JHEP}
\bibliography{references.bib}

\providecommand{\href}[2]{#2}\begingroup\justify\begin{thebibliography}{10}

\bibitem{Olive_2014}
K.~Olive, \emph{Review of particle physics}, \href{https://dx.doi.org/10.1088/1674-1137/38/9/090001}{\emph{Chinese Physics C} {\bf 38} (Aug. 2014) 090001}.

\bibitem{Planck:2018vyg}
{\scshape Planck}, N.~Aghanim et~al., \emph{{Planck 2018 results. VI. Cosmological parameters}}, \href{https://dx.doi.org/10.1051/0004-6361/201833910}{\emph{Astron. Astrophys.} {\bf 641} (2020) A6} [\href{https://arxiv.org/abs/1807.06209}{{\tt arXiv:1807.06209}}].

\bibitem{Sakharov:1967dj}
A.~D. Sakharov, \emph{{Violation of CP Invariance, C asymmetry, and baryon asymmetry of the universe}}, \href{https://dx.doi.org/10.1070/PU1991v034n05ABEH002497}{\emph{Pisma Zh. Eksp. Teor. Fiz.} {\bf 5} (1967) 32--35}.

\bibitem{Kuzmin:1985mm}
V.~A. Kuzmin, V.~A. Rubakov and M.~E. Shaposhnikov, \emph{{On the Anomalous Electroweak Baryon Number Nonconservation in the Early Universe}}, \href{https://dx.doi.org/10.1016/0370-2693(85)91028-7}{\emph{Phys. Lett. B} {\bf 155} (1985) 36}.

\bibitem{GAVELA_1994}
M.~B. Gavela, P.~Hern\'andez, J.~Orloff and O.~P\`ene, \emph{Standard model {CP}-violation and baryon asymmetry}, \href{https://dx.doi.org/10.1142/s0217732394000629}{\emph{Modern Physics Letters A} {\bf 09} (Mar. 1994) 795–809}.

\bibitem{Huet_1995}
P.~Huet and E.~Sather, \emph{Electroweak baryogenesis and standard model {CP} violation}, \href{https://dx.doi.org/10.1103/physrevd.51.379}{\emph{Physical Review D} {\bf 51} (Jan. 1995) 379–394}.

\bibitem{Dolgov:1981hv}
A.~D. Dolgov and Y.~B. Zeldovich, \emph{{Cosmology and Elementary Particles}}, \href{https://dx.doi.org/10.1103/RevModPhys.53.1}{\emph{Rev. Mod. Phys.} {\bf 53} (1981) 1--41}.

\bibitem{Klinkhamer:1984di}
F.~R. Klinkhamer and N.~S. Manton, \emph{{A Saddle Point Solution in the Weinberg-Salam Theory}}, \href{https://dx.doi.org/10.1103/PhysRevD.30.2212}{\emph{Phys. Rev. D} {\bf 30} (1984) 2212}.

\bibitem{Davidson_2008}
S.~Davidson, E.~Nardi and Y.~Nir, \emph{Leptogenesis}, \href{https://dx.doi.org/10.1016/j.physrep.2008.06.002}{\emph{Physics Reports} {\bf 466} (Sept. 2008) 105–177}.

\bibitem{Buchmuller_2005}
W.~Buchmüller, R.~Peccei and T.~Yanagida, \emph{Leptogenesis as the origin of matter}, \href{https://dx.doi.org/10.1146/annurev.nucl.55.090704.151558}{\emph{Annual Review of Nuclear and Particle Science} {\bf 55} (Dec. 2005) 311–355}.

\bibitem{Fukugita:1986hr}
M.~Fukugita and T.~Yanagida, \emph{{Baryogenesis Without Grand Unification}}, \href{https://dx.doi.org/10.1016/0370-2693(86)91126-3}{\emph{Phys. Lett. B} {\bf 174} (1986) 45--47}.

\bibitem{Luty_1992}
M.~A. Luty, \emph{Baryogenesis via leptogenesis}, \href{https://dx.doi.org/10.1103/PhysRevD.45.455}{\emph{Phys. Rev. D} {\bf 45} (Jan 1992) 455--465}.

\bibitem{Buchmuller:2002rq}
W.~Buchmuller, P.~Di~Bari and M.~Plumacher, \emph{{Cosmic microwave background, matter - antimatter asymmetry and neutrino masses}}, \href{https://dx.doi.org/10.1016/S0550-3213(02)00737-X}{\emph{Nucl. Phys. B} {\bf 643} (2002) 367--390} [\href{https://arxiv.org/abs/hep-ph/0205349}{{\tt arXiv:hep-ph/0205349}}].

\bibitem{Buchmuller_pedestrians}
W.~Buchmüller, P.~Di~Bari and M.~Plümacher, \emph{Leptogenesis for pedestrians}, \href{https://dx.doi.org/10.1016/j.aop.2004.02.003}{\emph{Annals of Physics} {\bf 315} (Feb. 2005) 305–351}.

\bibitem{Minkowski:1977sc}
P.~Minkowski, \emph{{$\mu \to e\gamma$ at a Rate of One Out of $10^{9}$ Muon Decays?}}, \href{https://dx.doi.org/10.1016/0370-2693(77)90435-X}{\emph{Phys. Lett. B} {\bf 67} (1977) 421--428}.

\bibitem{Yanagida:1979as}
T.~Yanagida, \emph{{Horizontal gauge symmetry and masses of neutrinos}}, {\emph{Conf. Proc. C} {\bf 7902131} (1979) 95--99}.

\bibitem{Magg:1980ut}
M.~Magg and C.~Wetterich, \emph{{Neutrino Mass Problem and Gauge Hierarchy}}, \href{https://dx.doi.org/10.1016/0370-2693(80)90825-4}{\emph{Phys. Lett. B} {\bf 94} (1980) 61--64}.

\bibitem{Mohapatra_1981}
R.~N. Mohapatra and G.~Senjanovi\ifmmode~\acute{c}\else \'{c}\fi{}, \emph{Neutrino masses and mixings in gauge models with spontaneous parity violation}, \href{https://dx.doi.org/10.1103/PhysRevD.23.165}{\emph{Phys. Rev. D} {\bf 23} (Jan 1981) 165--180}.

\bibitem{Lazarides_1981}
G.~Lazarides, Q.~Shafi and C.~Wetterich, \emph{Proton lifetime and fermion masses in an so(10) model}, \href{https://dx.doi.org/https://doi.org/10.1016/0550-3213(81)90354-0}{\emph{Nuclear Physics B} {\bf 181} (1981) 287--300}.

\bibitem{Foot:1988aq}
R.~Foot, H.~Lew, X.~G. He and G.~C. Joshi, \emph{{Seesaw Neutrino Masses Induced by a Triplet of Leptons}}, \href{https://dx.doi.org/10.1007/BF01415558}{\emph{Z. Phys. C} {\bf 44} (1989) 441}.

\bibitem{Ma_1998}
E.~Ma, \emph{Pathways to naturally small neutrino masses}, \href{https://dx.doi.org/10.1103/physrevlett.81.1171}{\emph{Physical Review Letters} {\bf 81} (Aug. 1998) 1171–1174}.

\bibitem{Cui_2012}
Y.~Cui, L.~Randall and B.~Shuve, \emph{A wimpy baryogenesis miracle}, \href{https://dx.doi.org/10.1007/jhep04(2012)075}{\emph{Journal of High Energy Physics} {\bf 2012} (Apr. 2012) }.

\bibitem{Akhmedov_1998}
E.~K. Akhmedov, V.~A. Rubakov and A.~Y. Smirnov, \emph{Baryogenesis via neutrino oscillations}, \href{https://dx.doi.org/10.1103/physrevlett.81.1359}{\emph{Physical Review Letters} {\bf 81} (Aug. 1998) 1359–1362}.

\bibitem{Asaka_2005}
T.~Asaka and M.~Shaposhnikov, \emph{The {$\nu$MSM}, dark matter and baryon asymmetry of the universe}, \href{https://dx.doi.org/10.1016/j.physletb.2005.06.020}{\emph{Physics Letters B} {\bf 620} (July 2005) 17–26}.

\bibitem{Drewes_2018}
M.~Drewes, B.~Garbrecht, P.~Hernández, M.~Kekic, J.~Lopez-Pavon, J.~Racker et~al., \emph{Ars leptogenesis}, \href{https://dx.doi.org/10.1142/s0217751x18420022}{\emph{International Journal of Modern Physics A} {\bf 33} (Feb. 2018) 1842002}.

\bibitem{Davidson_2002}
S.~Davidson and A.~Ibarra, \emph{A lower bound on the right-handed neutrino mass from leptogenesis}, \href{https://dx.doi.org/10.1016/s0370-2693(02)01735-5}{\emph{Physics Letters B} {\bf 535} (May 2002) 25–32}.

\bibitem{Fornal:2018eol}
B.~Fornal and B.~Grinstein, \emph{{Dark Matter Interpretation of the Neutron Decay Anomaly}}, \href{https://dx.doi.org/10.1103/PhysRevLett.120.191801}{\emph{Phys. Rev. Lett.} {\bf 120} (2018) 191801} [\href{https://arxiv.org/abs/1801.01124}{{\tt arXiv:1801.01124}}].

\bibitem{Alonso-Alvarez:2021oaj}
G.~Alonso-{\'A}lvarez, G.~Elor, M.~Escudero, B.~Fornal, B.~Grinstein and J.~Martin~Camalich, \emph{{Strange physics of dark baryons}}, \href{https://dx.doi.org/10.1103/PhysRevD.105.115005}{\emph{Phys. Rev. D} {\bf 105} (2022) 115005} [\href{https://arxiv.org/abs/2111.12712}{{\tt arXiv:2111.12712}}].

\bibitem{Baym:2018ljz}
G.~Baym, D.~H. Beck, P.~Geltenbort and J.~Shelton, \emph{{Testing dark decays of baryons in neutron stars}}, \href{https://dx.doi.org/10.1103/PhysRevLett.121.061801}{\emph{Phys. Rev. Lett.} {\bf 121} (2018) 061801} [\href{https://arxiv.org/abs/1802.08282}{{\tt arXiv:1802.08282}}].

\bibitem{McKeen:2018xwc}
D.~McKeen, A.~E. Nelson, S.~Reddy and D.~Zhou, \emph{{Neutron stars exclude light dark baryons}}, \href{https://dx.doi.org/10.1103/PhysRevLett.121.061802}{\emph{Phys. Rev. Lett.} {\bf 121} (2018) 061802} [\href{https://arxiv.org/abs/1802.08244}{{\tt arXiv:1802.08244}}].

\bibitem{McKeen:2020oyr}
D.~McKeen, M.~Pospelov and N.~Raj, \emph{{Cosmological and astrophysical probes of dark baryons}}, \href{https://dx.doi.org/10.1103/PhysRevD.103.115002}{\emph{Phys. Rev. D} {\bf 103} (2021) 115002} [\href{https://arxiv.org/abs/2012.09865}{{\tt arXiv:2012.09865}}].

\bibitem{Garces_2026}
J.~P. Garcés, F.~Goertz and M.~Hager, \emph{Dirac leptogenesis with charged leptons},  \href{https://arxiv.org/abs/2611.25029}{{\tt arXiv:2611.25029}}.

\bibitem{Kosower_1984}
D.~A. Kosower, L.~J. Hall and L.~M. Krauss, \emph{{LOW-ENERGY BARYOSYNTHESIS}}, \href{https://dx.doi.org/10.1016/0370-2693(85)90461-7}{\emph{Phys. Lett. B} {\bf 150} (1985) 436--440}.

\bibitem{Dev_2015}
P.~S.~B. Dev and R.~N. Mohapatra, \emph{Tev scale model for baryon and lepton number violation and resonant baryogenesis}, \href{https://dx.doi.org/10.1103/physrevd.92.016007}{\emph{Physical Review D} {\bf 92} (July 2015) }.

\bibitem{Aitken_2017}
K.~Aitken, D.~McKeen, T.~Neder and A.~E. Nelson, \emph{Baryogenesis from oscillations of charmed or beautiful baryons}, \href{https://dx.doi.org/10.1103/physrevd.96.075009}{\emph{Physical Review D} {\bf 96} (Oct. 2017) }.

\bibitem{Allahverdi_2018}
R.~Allahverdi, P.~B. Dev and B.~Dutta, \emph{A simple testable model of baryon number violation: Baryogenesis, dark matter, neutron–antineutron oscillation and collider signals}, \href{https://dx.doi.org/10.1016/j.physletb.2018.02.019}{\emph{Physics Letters B} {\bf 779} (Apr. 2018) 262–268}.

\bibitem{Elor_2019}
G.~Elor, M.~Escudero and A.~E. Nelson, \emph{Baryogenesis and dark matter from $b$ mesons}, \href{https://dx.doi.org/10.1103/physrevd.99.035031}{\emph{Physical Review D} {\bf 99} (Feb. 2019) }.

\bibitem{Nelson_2019}
A.~E. Nelson and H.~Xiao, \emph{Baryogenesis from $b$ meson oscillations}, \href{https://dx.doi.org/10.1103/physrevd.100.075002}{\emph{Physical Review D} {\bf 100} (Oct. 2019) }.

\bibitem{Asaka_2020}
T.~Asaka, H.~Ishida and W.~Yin, \emph{Direct baryogenesis in the broken phase}, \href{https://dx.doi.org/10.1007/jhep07(2020)174}{\emph{Journal of High Energy Physics} {\bf 2020} (July 2020) }.

\bibitem{Fujikura_2024}
K.~Fujikura, S.~Girmohanta, Y.~Nakai and Z.~Zhang, \emph{Cold darkogenesis: Dark matter and baryon asymmetry in light of the pta signal}, \href{https://dx.doi.org/https://doi.org/10.1016/j.physletb.2024.139045}{\emph{Physics Letters B} {\bf 858} (2024) 139045}.

\bibitem{Bittar1}
P.~Bittar and G.~Burdman, \emph{Displaced vertex signals of low temperature baryogenesis}, \href{https://dx.doi.org/10.1103/1tw4-btvy}{\emph{Phys. Rev. D} {\bf 112} (Nov 2025) 095034}.

\bibitem{Bittar2}
P.~Bittar, G.~Burdman and G.~M. Salla, \emph{Spontaneous breaking of baryon number, baryogenesis, and the bajoron}, \href{https://dx.doi.org/10.1103/PhysRevD.112.055039}{\emph{Phys. Rev. D} {\bf 112} (Sep 2025) 055039}.

\bibitem{Sarkar:1996sn}
U.~Sarkar and R.~Adhikari, \emph{{Baryogenesis through R-parity violation}}, \href{https://dx.doi.org/10.1103/PhysRevD.55.3836}{\emph{Phys. Rev. D} {\bf 55} (1997) 3836--3843} [\href{https://arxiv.org/abs/hep-ph/9608209}{{\tt arXiv:hep-ph/9608209}}].

\bibitem{Huber:2005iz}
S.~J. Huber, \emph{{Baryogenesis with superheavy squarks}}, \href{https://dx.doi.org/10.1088/1475-7516/2006/02/008}{\emph{JCAP} {\bf 02} (2006) 008} [\href{https://arxiv.org/abs/hep-ph/0508208}{{\tt arXiv:hep-ph/0508208}}].

\bibitem{CuiSundrum_2012}
Y.~Cui and R.~Sundrum, \emph{Baryogenesis for weakly interacting massive particles}, \href{https://dx.doi.org/10.1103/physrevd.87.116013}{\emph{Physical Review D} {\bf 87} (June 2013) }.

\bibitem{Claudson_1984}
M.~Claudson, L.~J. Hall and I.~Hinchliffe, \emph{Cosmological baryon generation at low temperatures}, \href{https://dx.doi.org/https://doi.org/10.1016/0550-3213(84)90212-8}{\emph{Nuclear Physics B} {\bf 241} (1984) 309--332}.

\bibitem{Cheung_2013}
C.~Cheung and K.~Ishiwata, \emph{Baryogenesis with higher dimension operators}, \href{https://dx.doi.org/10.1103/physrevd.88.017901}{\emph{Physical Review D} {\bf 88} (July 2013) }.

\bibitem{Cui_2013}
Y.~Cui, \emph{Natural baryogenesis from unnatural supersymmetry}, \href{https://dx.doi.org/10.1007/jhep12(2013)067}{\emph{Journal of High Energy Physics} {\bf 2013} (Dec. 2013) }.

\bibitem{Baldes_2014}
I.~Baldes, N.~F. Bell, A.~Millar, K.~Petraki and R.~R. Volkas, \emph{The role of cp violating scatterings in baryogenesis—case study of the neutron portal}, \href{https://dx.doi.org/10.1088/1475-7516/2014/11/041}{\emph{Journal of Cosmology and Astroparticle Physics} {\bf 2014} (Nov. 2014) 041–041}.

\bibitem{github}
\url{https://github.com/skalia618/Baryogenesis}.

\bibitem{Angelopoulos_1987}
V.~Angelopoulos, J.~Ellis, H.~Kowalski, D.~Nanopoulos, N.~Tracas and F.~Zwirner, \emph{Search for new quarks suggested by the superstring}, \href{https://dx.doi.org/https://doi.org/10.1016/0550-3213(87)90637-7}{\emph{Nuclear Physics B} {\bf 292} (1987) 59--92}.

\bibitem{CMS_dijet}
{\scshape CMS}, \emph{Search for high mass dijet resonances with a new background prediction method in proton-proton collisions at $\sqrt{s}=13$ {TeV}}, \href{https://dx.doi.org/10.1007/jhep05(2020)033}{\emph{Journal of High Energy Physics} {\bf 2020} (May 2020) 033}.

\bibitem{Goity_1994}
J.~L. Goity and M.~Sher, \emph{{Bounds on $\Delta B = 1$ couplings in the supersymmetric standard model}}, \href{https://dx.doi.org/10.1016/0370-2693(94)01688-9}{\emph{Phys. Lett. B} {\bf 346} (1995) 69--74} [\href{https://arxiv.org/abs/hep-ph/9412208}{{\tt arXiv:hep-ph/9412208}}].

\bibitem{Litos_2014}
{\scshape Super-Kamiokande}, M.~Litos, K.~Abe, Y.~Hayato, T.~Iida, M.~Ikeda, K.~Iyogi et~al., \emph{Search for dinucleon decay into kaons in super-kamiokande}, \href{https://dx.doi.org/10.1103/PhysRevLett.112.131803}{\emph{Phys. Rev. Lett.} {\bf 112} (Apr 2014) 131803}.

\bibitem{Abe_2015}
{\scshape Super-Kamiokande}, K.~Abe, Y.~Hayato, T.~Iida, K.~Ishihara, J.~Kameda, Y.~Koshio et~al., \emph{Search for $n\ensuremath{-}\overline{n}$ oscillation in super-kamiokande}, \href{https://dx.doi.org/10.1103/PhysRevD.91.072006}{\emph{Phys. Rev. D} {\bf 91} (Apr 2015) 072006}.

\bibitem{SNO_2022}
{\scshape SNO+}, A.~Allega et~al., \emph{{Improved search for invisible modes of nucleon decay in water with the SNO+ detector}}, \href{https://dx.doi.org/10.1103/PhysRevD.105.112012}{\emph{Phys. Rev. D} {\bf 105} (2022) 112012} [\href{https://arxiv.org/abs/2205.06400}{{\tt arXiv:2205.06400}}].

\bibitem{ATLAS:2019fgd}
{\scshape ATLAS}, G.~Aad et~al., \emph{{Search for new resonances in mass distributions of jet pairs using 139 fb$^{-1}$ of $pp$ collisions at $\sqrt{s}=13$ TeV with the ATLAS detector}}, \href{https://dx.doi.org/10.1007/JHEP03(2020)145}{\emph{JHEP} {\bf 03} (2020) 145} [\href{https://arxiv.org/abs/1910.08447}{{\tt arXiv:1910.08447}}].

\bibitem{CMS_dijetpairs}
{\scshape CMS}, \emph{Search for resonant and nonresonant production of pairs of dijet resonances in proton-proton collisions at $\sqrt{s}=13$ {TeV}}, \href{https://dx.doi.org/10.1007/jhep07(2023)161}{\emph{Journal of High Energy Physics} {\bf 2023} (July 2023) 161}.

\bibitem{CMS:2023tep}
{\scshape CMS}, A.~Hayrapetyan et~al., \emph{{Search for Narrow Trijet Resonances in Proton-Proton Collisions at $\sqrt{s}=13$ TeV}}, \href{https://dx.doi.org/10.1103/PhysRevLett.133.011801}{\emph{Phys. Rev. Lett.} {\bf 133} (2024) 011801} [\href{https://arxiv.org/abs/2310.14023}{{\tt arXiv:2310.14023}}].

\bibitem{Han:2023djl}
T.~Han, I.~M. Lewis, H.~Liu, Z.~Liu and X.~Wang, \emph{{A guide to diagnosing colored resonances at hadron colliders}}, \href{https://dx.doi.org/10.1007/JHEP08(2023)173}{\emph{JHEP} {\bf 08} (2023) 173} [\href{https://arxiv.org/abs/2306.00079}{{\tt arXiv:2306.00079}}].

\bibitem{Cui:2014twa}
Y.~Cui and B.~Shuve, \emph{{Probing Baryogenesis with Displaced Vertices at the LHC}}, \href{https://dx.doi.org/10.1007/JHEP02(2015)049}{\emph{JHEP} {\bf 02} (2015) 049} [\href{https://arxiv.org/abs/1409.6729}{{\tt arXiv:1409.6729}}].

\bibitem{Liu:2015bma}
Z.~Liu and B.~Tweedie, \emph{{The Fate of Long-Lived Superparticles with Hadronic Decays after LHC Run 1}}, \href{https://dx.doi.org/10.1007/JHEP06(2015)042}{\emph{JHEP} {\bf 06} (2015) 042} [\href{https://arxiv.org/abs/1503.05923}{{\tt arXiv:1503.05923}}].

\bibitem{Liu:2020vur}
J.~Liu, Z.~Liu, L.-T. Wang and X.-P. Wang, \emph{{Enhancing Sensitivities to Long-lived Particles with High Granularity Calorimeters at the LHC}}, \href{https://dx.doi.org/10.1007/JHEP11(2020)066}{\emph{JHEP} {\bf 11} (2020) 066} [\href{https://arxiv.org/abs/2005.10836}{{\tt arXiv:2005.10836}}].

\bibitem{Liu:2018wte}
J.~Liu, Z.~Liu and L.-T. Wang, \emph{{Enhancing Long-Lived Particles Searches at the LHC with Precision Timing Information}}, \href{https://dx.doi.org/10.1103/PhysRevLett.122.131801}{\emph{Phys. Rev. Lett.} {\bf 122} (2019) 131801} [\href{https://arxiv.org/abs/1805.05957}{{\tt arXiv:1805.05957}}].

\bibitem{Alimena:2019zri}
J.~Alimena et~al., \emph{{Searching for long-lived particles beyond the Standard Model at the Large Hadron Collider}}, \href{https://dx.doi.org/10.1088/1361-6471/ab4574}{\emph{J. Phys. G} {\bf 47} (2020) 090501} [\href{https://arxiv.org/abs/1903.04497}{{\tt arXiv:1903.04497}}].

\bibitem{Han:2010rf}
T.~Han, I.~Lewis and Z.~Liu, \emph{{Colored Resonant Signals at the LHC: Largest Rate and Simplest Topology}}, \href{https://dx.doi.org/10.1007/JHEP12(2010)085}{\emph{JHEP} {\bf 12} (2010) 085} [\href{https://arxiv.org/abs/1010.4309}{{\tt arXiv:1010.4309}}].

\bibitem{Ball:2013hta}
{\scshape NNPDF}, R.~D. Ball, V.~Bertone, S.~Carrazza, L.~Del~Debbio, S.~Forte, A.~Guffanti et~al., \emph{{Parton distributions with QED corrections}}, \href{https://dx.doi.org/10.1016/j.nuclphysb.2013.10.010}{\emph{Nucl. Phys. B} {\bf 877} (2013) 290--320} [\href{https://arxiv.org/abs/1308.0598}{{\tt arXiv:1308.0598}}].

\bibitem{BasiBeneito:2025mfq}
A.~Bas~i Beneito, S.~Fajfer and A.~A. Petrov, \emph{{New Avenues for $|\Delta B|$ = 2 Processes Beyond Neutron-Antineutron Oscillations}}, \href{https://dx.doi.org/10.1007/JHEP03(2026)124}{\emph{JHEP} {\bf 03} (2026) 124} [\href{https://arxiv.org/abs/2511.05657}{{\tt arXiv:2511.05657}}].

\bibitem{BasiBeneito:2026feb}
A.~Bas~i. Beneito, A.~Palavri{\'c} and A.~Sainaghi, \emph{{EFT pathways to |{\ensuremath{\Delta}}B| = 2: chiral constructions and phenomenology}}, \href{https://dx.doi.org/10.1007/JHEP09(2026)091}{\emph{JHEP} {\bf 09} (2026) 091} [\href{https://arxiv.org/abs/2604.25989}{{\tt arXiv:2604.25989}}].

\bibitem{Buchoff_2016}
M.~I. Buchoff and M.~Wagman, \emph{Perturbative renormalization of neutron-antineutron operators}, \href{https://dx.doi.org/10.1103/physrevd.93.016005}{\emph{Physical Review D} {\bf 93} (Jan. 2016) }.

\bibitem{DUNE:2020fgq}
{\scshape DUNE}, B.~Abi et~al., \emph{{Prospects for beyond the Standard Model physics searches at the Deep Underground Neutrino Experiment}}, \href{https://dx.doi.org/10.1140/epjc/s10052-021-09007-w}{\emph{Eur. Phys. J. C} {\bf 81} (2021) 322} [\href{https://arxiv.org/abs/2008.12769}{{\tt arXiv:2008.12769}}].

\bibitem{Theia:2019non}
{\scshape Theia}, M.~Askins et~al., \emph{{THEIA: an advanced optical neutrino detector}}, \href{https://dx.doi.org/10.1140/epjc/s10052-020-7977-8}{\emph{Eur. Phys. J. C} {\bf 80} (2020) 416} [\href{https://arxiv.org/abs/1911.03501}{{\tt arXiv:1911.03501}}].

\bibitem{Dreiner_2010}
H.~K. Dreiner, H.~E. Haber and S.~P. Martin, \emph{Two-component spinor techniques and feynman rules for quantum field theory and supersymmetry}, \href{https://dx.doi.org/10.1016/j.physrep.2010.05.002}{\emph{Physics Reports} {\bf 494} (Sept. 2010) 1–196}.

\bibitem{Cannoni_2016}
M.~Cannoni, \emph{Relativistic and nonrelativistic annihilation of dark matter: a sanity check using an effective field theory approach}, \href{https://dx.doi.org/10.1140/epjc/s10052-016-3991-2}{\emph{The European Physical Journal C} {\bf 76} (Mar. 2016) }.

\bibitem{Husdal_2016}
L.~Husdal, \emph{On effective degrees of freedom in the early universe}, \href{https://dx.doi.org/10.3390/galaxies4040078}{\emph{Galaxies} {\bf 4} (Dec. 2016) 78}.

\end{thebibliography}\endgroup

\clearpage
\appendix
\renewcommand{\theHfigure}{\thesection.\arabic{figure}}
\renewcommand{\theHtable}{\thesection.\arabic{table}}
\makeatletter 
\renewcommand\onecolumngrid{
\do@columngrid{one}{\@ne}%
\def\set@footnotewidth{\onecolumngrid}
\def\footnoterule{\kern-6pt\hrule width 1.5in\kern6pt}%
}
\makeatother
\onecolumngrid

\renewcommand{\theequation}{A-\arabic{equation}}
\renewcommand{\thefigure}{A-\arabic{figure}}
\setcounter{equation}{0}
\setcounter{figure}{0}
\section{Decay asymmetry}
\label{app:asym}

In this appendix, we derive the decay asymmetry of $\psi_1$ quoted in \eqrefRange{eps1}{eps2}.  Throughout this calculation, we utilize the two-component spinor notation outlined in \citeR{Dreiner_2010}.  We will treat all quarks as massless and fix all quark flavors ({\em i.e.} we do not sum over $i,j,k$), unless otherwise specified.  As described in \secref{model}, $\psi_1$ has two decay channels: the baryon-conserving channel $\psi_1\rightarrow\psi_2u\bar u$ and the baryon-violating channel $\psi_1\rightarrow udd$.  Let us begin by computing the baryon-conserving decay rate.  The amplitude for this decay is given by
\begin{equation}\label{eq:3body_amp}
    \M(\psi_1\rightarrow\psi_2u_i\bar u_j)=\frac{K_{21,ji}}{M^2}[y(p_3)y(p_4)][y^\dagger(p_1)x^\dagger(p_2)]+\frac{K_{12,ji}}{M^2}[x(p_1)y(p_4)][x^\dagger(p_3)x^\dagger(p_2)].
\end{equation}
Here $p_1,p_2,p_3,p_4$ denote the momenta of $\psi_1,u_i,\psi_2,\bar u_j$, respectively.  The two contributions come from the two possible spinor contraction pairings of $\psi_{1,2}$ with $u^c_j$ and $u_i^{c\dagger}$ [as in the third term of \eqref{lagrangian_ir}].  The corresponding decay rate is obtained by averaging over the spin of the initial state and summing over the colors and spins of the final states
\begin{align}
    \Gamma_{D,0}&=\frac1{4m_1}\sum_\mathrm{colors,\,spins}\int d\Pi_{234}\tilde\delta_{1,234}\,|\M(\psi_1\rightarrow\psi_2u_i\bar u_j)|^2\\
    &=\frac3{4m_1M^4}\int d\Pi_{234}\tilde\delta_{1,234}\,\Bigg(|K_{12,ij}|^2\Tr[(p_1\cdot\sigma)(p_2\cdot\bar\sigma)]\Tr[(p_3\cdot\bar\sigma)(p_4\cdot\sigma)]\nl
    \qquad\qquad\qquad\qquad\qquad-2\Re\left[K_{12,ij}K_{12,ji}\right]\Tr[m_1(p_4\cdot\sigma)m_2(p_2\cdot\bar\sigma)]\nl
    \qquad\qquad\qquad\qquad\qquad+|K_{12,ji}|^2\Tr[(p_1\cdot\bar\sigma)(p_4\cdot\sigma)]\Tr[(p_3\cdot\sigma)(p_2\cdot\bar\sigma)]\Bigg)\\
    &=\frac3{M^4}\int d\Pi_{234}\tilde\delta_{1,234}\,\Bigg(|K_{12,ij}|^2|\p_2|(p_3\cdot p_4)-\Re\left[K_{12,ij}K_{12,ji}\right]m_2(p_2\cdot p_4)\nl
    \qquad\qquad\qquad\qquad+|K_{12,ji}|^2|\p_4|(p_2\cdot p_3)\Bigg).
\label{eq:3body}\end{align}
Here we take $\psi_1$ to be at rest, so $p_1=(m_1,0,0,0)$.

Let us evaluate each term in \eqref{3body} separately.  For the first term, it is helpful to use the momentum-conservation delta functions to integrate over $d^3\p_2$.  The remaining energy-conservation delta function then enforces
\begin{equation}
    m_1=|\p_3+\p_4|+E_3+|\p_4|\implies2p_3\cdot p_4=2E_3|\p_4|-2\p_3\cdot\p_4=2m_1E_3+2m_1|\p_4|-m_1^2-m_2^2.
\end{equation}
The first term in \eqref{3body} can then be written as
\begin{equation}\label{eq:3body_first}
    \frac{3|K_{12,ij}|^2}{8(2\pi)^3M^4}\int d|\p_3|d|\p_4|d(\cos\theta)\,\frac{|\p_3|^2|\p_4|}{E_3}\delta(m_1-|\p_3+\p_4|-E_3-|\p_4|)(2m_1E_3+2m_1|\p_4|-m_1^2-m_2^2)
\end{equation}
where $\theta$ is the angle between $\p_3$ and $\p_4$.  The delta function here can be used to integrate over $d(\cos\theta)$.  Doing so will impose restrictions on the integration range in the $|\p_3|,|\p_4|$-plane.  It is straightforward to understand these limits from the triangle inequality
\begin{equation}
    \big||\p_3|-|\p_4|\big|<|\p_3+\p_4|<|\p_3|+|\p_4|,
\end{equation}
which implies
\begin{align}
    E_3+|\p_3|&<m_1,\\
    E_3-|\p_3|+2|\p_4|&<m_1,\\
    E_3+|\p_3|+2|\p_4|&>m_1.
\end{align}
We denote the region in the $|\p_3|,|\p_4|$-plane bounded by these curves by $\mathcal T_1$.  Using
\begin{equation}
    |\p_3+\p_4|^2=|\p_3|^2+|\p_4|^2+2|\p_3||\p_4|\cos\theta,
\end{equation}
we can also compute the factor acquired by integrating over the delta function.  \eqref{3body_first} then becomes
\begin{align}
    &\frac{3|K_{12,ij}|^2}{64\pi^3M^4}\int_{\mathcal T_1}d|\p_3|d|\p_4|\,\frac{|\p_3|}{E_3}(m_1-E_3-|\p_4|)(2m_1E_3+2m_1|\p_4|-m_1^2-m_2^2)\\
    &\qquad=\frac{|K_{12,ij}|^2}{2048\pi^3m_1^3M^4}\left((m_1^4-m_2^4)(m_1^4-8m_1^2m_2^2+m_2^4)+24m_1^4m_2^4\log\frac{m_1}{m_2}\right).
\label{eq:final_term1}\end{align}
The third term in \eqref{3body} will evaluate to the same expression (with the $i,j$ flavor indices interchanged).

Let us now compute the second term in \eqref{3body}.  Here it is instead advantageous to integrate over $d^3\p_3$ using the momentum-conservation delta functions.  The energy-conservation delta function then enforces
\begin{equation}
    m_2^2+|\p_2+\p_4|^2=(m_1-|\p_2|-|\p_4|)^2\implies 2p_2\cdot p_4=2m_1|\p_2|+2m_1|\p_4|-m_1^2+m_2^2.
\end{equation}
The second term of \eqref{3body} can therefore be written as
\begin{align}
    -\frac{3\Re[K_{12,ij}K_{12,ji}]m_2}{64\pi^3M^4}&\int d|\p_2|d|\p_4|d(\cos\theta)\,\frac{|\p_2||\p_4|}{\sqrt{m_2^2+|\p_2+\p_4|^2}}\delta\left(m_1-|\p_2|-\sqrt{m_2^2+|\p_2+\p_4|^2}-|\p_4|\right)\nl
    \qquad\qquad\qquad\qquad\cdot(2m_1|\p_2|+2m_1|\p_4|-m_1^2+m_2^2)\\
    &=-\frac{3\Re[K_{12,ij}K_{12,ji}]m_2}{64\pi^3M^4}\int_{\mathcal T_2}d|\p_2|d|\p_4|(2m_1|\p_2|+2m_1|\p_4|-m_1^2+m_2^2),
\label{eq:3body_second}\end{align}
where the region $\mathcal T_2$ is bounded by
\begin{align}
    |\p_2|+|\p_4|&>\frac{m_1^2-m_2^2}{2m_1},\\
    |\p_2|+|\p_4|&<m_1,\\
    |\p_2|+|\p_4|-\frac{2|\p_2||\p_4|}{m_1}&<\frac{m_1^2-m_2^2}{2m_1}.
\end{align}
\eqref{3body_second} evaluates to
\begin{equation}
    -\frac{\Re[K_{12,ij}K_{12,ji}]m_2}{512\pi^3m_1^2M^4}\left((m_1^2-m_2^2)(m_1^4+10m_1^2m_2^2+m_2^4)-12m_1^2m_2^2(m_1^2+m_2^2)\log\frac{m_1}{m_2}\right).
\label{eq:final_term2}\end{equation}

Now let us compute the baryon-violating decay $\psi_1\rightarrow udd$.  This process can be decomposed into tree- and loop-level contributions as in \eqref{decay_amp}.  The tree-level amplitude is given by
\begin{equation}
    c_0\A_0(\psi_1\rightarrow u_id_jd_k)=\frac{D_{1,i,jk}^*}{M^2}[y^\dagger(p_1)x^\dagger(p_2)][x^\dagger(p_3)x^\dagger(p_4)],
\end{equation}
where $p_1,p_2,p_3,p_4$ denote the momenta of $\psi_1,u_i,d_j,d_k$, respectively.  The corresponding decay rate is%
\footnote{\label{ftnt:factor_of_2}%
Note that \eqref{final_term3} is the decay rate to fixed flavors $u_id_jd_k$.  When summing over all flavors [as in \eqref{eps1}], we must introduce a factor of $1/2$ because of the antisymmetry of $\lambda_{jk}$.  The same is true for the decay rate difference in \eqref{final_term4}.}
\begin{equation}\label{eq:final_term3}
    \Gamma_{D,B}^\mathrm{(tree)}=\frac{6|D_{1,i,jk}|^2}{M^4}\int d\Pi_{234}\tilde\delta_{1,234}\,|\p_2|(p_3\cdot p_4)=\frac{|D_{1,i,jk}|^2m_1^5}{1024\pi^3M^4}.
\end{equation}
At loop level, the decay rates to baryons and anti-baryons differ by
\begin{equation}
    \GDDB=\frac{\Im[c_0c_1^*]}{m_1}\sum_\mathrm{colors,\,spins}\int d\Pi_{234}\tilde\delta_{1,234}\Im\left[\A_0(\psi_1\rightarrow u_id_jd_k)^*\A_1(\psi_1\rightarrow u_id_jd_k)\right]
\end{equation}
The coefficient of the loop amplitude is
\begin{equation}
    c_1=\frac{K_{12,\ell i}D_{2,\ell,jk}^*}{M^4}.
\end{equation}
The imaginary part of the rest of the amplitude can be found by applying the Cutkosky rules along the blue cut shown in \figref{decay}
\begin{equation}
    2\Im[\A_1(\psi_1\rightarrow{u_id_jd_k})]=\sum_{\ell,\,\mathrm{spins}}\int d\Pi_{56}\tilde\delta_{1,256}\A_0(\psi_1\rightarrow\psi_2 u_i\bar u_\ell)\A_0(\psi_2\bar u_\ell\rightarrow d_jd_k),
\end{equation}
where $\A_0(\psi_1\rightarrow\psi_2 u_i\bar u_\ell)$ includes only the second term in \eqref{3body_amp},%
\footnote{The other term would have coefficient $c_1\propto K_{21,\ell i}D_{2,\ell,jk}^*$, and the resulting asymmetry would be proportional to
\begin{equation}
    \Im[D_{1,i,jk}^*K_{21,\ell i}^*D_{2,\ell,jk}]=\Im[\kappa^*_{1,i}\lambda^*_{jk}\kappa^*_{2,\ell}\kappa_{1,i}\kappa_{2,\ell}\lambda_{jk}]=0.
\end{equation}}
and
\begin{equation}
    \A_0(\psi_2\bar u_\ell\rightarrow d_jd_k)=[y^\dagger(p_5)y^\dagger(p_6)][x^\dagger(p_3)x^\dagger(p_4)]
\end{equation}
with $p_5,p_6$ denoting the momenta of $\psi_2,\bar u_\ell$, respectively.  We then find
\begin{align}
    \GDDB&=12\Im[c_0c_1^*]m_2\int d\Pi_{2\ldots6}\tilde\delta_{1,234}\tilde\delta_{1,256}\,(p_2\cdot p_6)(p_3\cdot p_4)\\
    &=\frac{3\Im[c_0c_1^*]m_2}{2(2\pi)^3}\int d\Pi_{34}(p_3\cdot p_4)\int_{\mathcal T_2}d|\p_2|d|\p_6|\tilde\delta_{1,234}(2m_1|\p_2|+2m_1|\p_6|-m_1^2+m_2^2)\\
    &=\frac{3\Im[c_0c_1^*]m_2}{8(2\pi)^5}\int_{\mathcal T_2}d|\p_2|d|\p_6|\,(2m_1|\p_2|+2m_1|\p_6|-m_1^2+m_2^2)\nl
    \qquad\qquad\cdot\int\frac{d^3\p_3}{|\p_3||\p_2+\p_3|}\delta(m_1-|\p_2|-|\p_3|-|\p_2+\p_3|)(m_1|\p_3|-p_2\cdot p_3)\\
    &=\frac{3\Im[c_0c_1^*]m_2}{16(2\pi)^4}\int_{\mathcal T_2}d|\p_2|d|\p_6|\,(2m_1|\p_2|+2m_1|\p_6|-m_1^2+m_2^2)\int_{\frac{m_1}2-|\p_2|}^\frac{m_1}2\frac{d|\p_3|}{|\p_2|}(m_1^2-2m_1|\p_2|)\\
    &=\frac{3\Im[c_0c_1^*]m_2}{256\pi^4}\int_{\mathcal T_2}d|\p_2|d|\p_6|\,(2m_1|\p_2|+2m_1|\p_6|-m_1^2+m_2^2)(m_1^2-2m_1|\p_2|)\\
    &=\frac{\Im[D_{1,i,jk}^*K_{12,\ell i}^*D_{2,\ell,jk}]m_2}{8192\pi^4m_1^2M^6}\left((m_1^4-m_2^4)(m_1^4-8m_1^2m_2^2+m_2^4)+24m_1^4m_2^4\log\frac{m_1}{m_2}\right).
\label{eq:final_term4}\end{align}
Plugging \eqref[s]{final_term1}, (\ref{eq:final_term2}), (\ref{eq:final_term3}), and (\ref{eq:final_term4}) into the definition of the decay asymmetry in \eqref{asym_def} reproduces \eqrefRange{eps1}{eps2} with
\begin{align}\label{eq:g1}
    g_1(x)&=(1-x^4)(1-8x^2+x^4)-24x^4\log x,\\
    g_2(x)&=x\left((1-x^2)(1+10x^2+x^4)+12x^2(1+x^2)\log x\right).
\label{eq:g2}\end{align}

\renewcommand{\theequation}{B-\arabic{equation}}
\renewcommand{\thefigure}{B-\arabic{figure}}
\setcounter{equation}{0}
\setcounter{figure}{0}
\section{Cosmological evolution}
\label{app:cosmo_evol}

In this appendix, we outline the full details of the cosmological evolution discussed in \secref{cosmo}.  To begin, let us derive the rates of all relevant scattering processes.  For simplicity, we will utilize the high-temperature limits for all scattering rates.  Firstly, let us consider the rate $\GSB$ for the baryon-violating process $\psi_1\bar q\rightarrow qq$.  Really, this encompasses two distinct processes, $\psi_1\bar u_i\rightarrow d_jd_k$ and $\psi_1\bar d_j\rightarrow u_id_k$, which have slightly different cross-sections due to the form of the baryon-violating interaction in \eqref{lagrangian_ir}.  For fixed color of the incoming quark and fixed flavors of all quarks, the thermally averaged cross-sections for these two processes, in the limit $T\gg m_1,m_2$, are~\cite{Cannoni_2016}
\begin{align}\label{eq:crosssec1}
    \langle\sigma v_\mathrm{rel}\rangle(\psi_1\bar u_i\rightarrow d_jd_k)&=\frac{3|D_{1,i,jk}|^2}{4\pi M^4}T^2,\\
    \langle\sigma v_\mathrm{rel}\rangle(\psi_1\bar d_j\rightarrow u_id_k)&=\frac{|D_{1,i,jk}|^2}{4\pi M^4}T^2.
\label{eq:crosssec2}\end{align}
The number density of quarks of a given flavor is
\begin{equation}\label{eq:nquark}
    n_q=\frac{9\zeta(3)}{4\pi^2}T^3.
\end{equation}
Multiplying \eqref{nquark} by the sum over the incoming $\bar u_i$, $\bar d_j$, and $\bar d_k$ channels gives \eqref{GSB}; the last two channels each contribute \eqref{crosssec2}.  When summing over the ordered down-flavor indices, we include the factor of $1/2$ discussed in footnote~\ref{ftnt:factor_of_2}.  Ignoring asymmetries in scatterings, the CP-conjugate process $\psi_1q\rightarrow\bar q\bar q$ has the same rate, $\GSBB=\GSB$.  The rate $\GSO$ for the baryon-conserving process $\psi_1u\rightarrow\psi_2u$ can be computed similarly.  In the limit $T\gg m_1,m_2$, the thermally averaged cross-section has two contributions from the two possible spinor contractions [as in \eqref{3body_amp}]
\begin{align}
    \langle\sigma v_\mathrm{rel}\rangle(\psi_1 u_i\rightarrow \psi_2u_j)&=\frac{3|K_{12,ij}|^2}{8\pi M^4}T^2+\frac{|K_{12,ji}|^2}{8\pi M^4}T^2
\end{align}
(Note that the cross term does not contribute in the limit $T\gg m_1,m_2$.)  Again, combining this with the number density of quarks in \eqref{nquark} and summing over flavors gives \eqref{GS0}.  Finally, there is also the rate $\GSoff$ for the baryon-violating process $udd\rightarrow\bar u\bar d\bar d$ through an off-shell $\psi_2$ particle.  We define $\GSoff=\gamma_{\rm off}^{\eq}/n_{B,\eq}$, where $\gamma_{\rm off}^{\eq}$ is the equilibrium reaction density for $udd\to\bar u\bar d\bar d$.  In the contact limit $T\ll m_2,M$, its rate scales schematically as
\begin{equation}
    \GSoff\sim\frac{|D_{2,i,jk}|^4T^{11}}{m_2^2M^8}.
\end{equation}

Now let us derive the evolution equations for $Y_1,Y_2,Y_{\Delta B}$ in \eqrefRange{Y1evol}{YdelB_evol} in terms of these rates.  The abundance of $\psi_1$ is affected by several decay and scattering processes that we have discussed.  For each process which depletes $Y_1$, the inverse process will replenish it.  When all quantities are in equilibrium, these two processes must occur in equal number.  This leads to terms of the form
\begin{equation}\label{eq:Y1_partial}
    \dot Y_1\supset-\Gamma_{D,B}\left(Y_1-\frac{Y_B^3}{Y_{B,\eq}^3}Y_{1,\eq}\right),
\end{equation}
where
\begin{align}\label{eq:Yeq_def}
    Y_{i,\eq}(T)&=\frac{45}{2\pi^4g_{*s}(T)}\int d\xi\,\frac{\xi^2}{1+\exp\left(\sqrt{\left(\frac{m_i}T\right)^2+\xi^2}\right)},\\
    Y_{B,\eq}&=6Y_\eq^{(0)}.
\end{align}
The first term in \eqref{Y1_partial} represents depletion of $Y_1$ via the decay $\psi_1\rightarrow udd$, while the second represents the inverse process $udd\rightarrow\psi_1$.  The latter process must scale with $Y_B^3$ because it involves three quarks (which we assume to all have equal abundance).  Because these two processes must cancel when $Y_1=Y_{1,\eq}$ and $Y_B=Y_{B,\eq}$, this forces the form in \eqref{Y1_partial}.  We can derive similar terms corresponding to other processes.  The evolution of $Y_1$, in its entirety, is given by%
\footnote{Note that $\GSB$ and $\GSO$, as computed at the beginning of this appendix, are defined for $Y_B=Y_{B,\eq}$, and so we must introduce factors of $Y_B/Y_{B,\eq}$ or $Y_{\bar B}/Y_{B,\eq}$ for the forward processes in \eqref{Y1_full} as well.}
\begin{align}\label{eq:Y1_full}
    \dot Y_1&=-\GDB\left(Y_1-\frac{Y_B^3}{Y_{B,\eq}^3}Y_{1,\eq}\right)-\GDBB\left(Y_1-\frac{Y_{\bar B}^3}{Y_{B,\eq}^3}Y_{1,\eq}\right)-\GDO\left(Y_1-\frac{Y_2Y_BY_{\bar B}}{Y_{2,\eq}Y_{B,\eq}^2}Y_{1,\eq}\right)\nl
    -\GSB\left(\frac{Y_{\bar B}}{Y_{B,\eq}}Y_1-\frac{Y_B^2}{Y_{B,\eq}^2}Y_{1,\eq}\right)-\GSB\left(\frac{Y_B}{Y_{B,\eq}}Y_1-\frac{Y_{\bar B}^2}{Y_{B,\eq}^2}Y_{1,\eq}\right)\nl
    -\GSO\left(\frac{Y_B}{Y_{B,\eq}}Y_1-\frac{Y_2Y_B}{Y_{2,\eq}Y_{B,\eq}}Y_{1,\eq}\right)-\GSO\left(\frac{Y_{\bar B}}{Y_{B,\eq}}Y_1-\frac{Y_2Y_{\bar B}}{Y_{2,\eq}Y_{B,\eq}}Y_{1,\eq}\right).
\end{align}
The terms in \eqref{Y1_full} correspond to the processes: $\psi_1\rightarrow udd$, $\psi_1\rightarrow\bar u\bar d\bar d$, $\psi_1\rightarrow\psi_2u\bar u$, $\psi_1\bar q\rightarrow qq$, $\psi_1q\rightarrow\bar q\bar q$, $\psi_1u\rightarrow\psi_2u$, and $\psi_1\bar u\rightarrow\psi_2\bar u$, respectively.  We can derive a similar evolution equation for $Y_2$
\begin{align}\label{eq:Y2_full}
    \dot Y_2&=-\GDB^{(2)}\left(Y_2-\frac{Y_B^3}{Y_{B,\eq}^3}Y_{2,\eq}\right)-\GDBB^{(2)}\left(Y_2-\frac{Y_{\bar B}^3}{Y_{B,\eq}^3}Y_{2,\eq}\right)+\GDO\left(Y_1-\frac{Y_2Y_BY_{\bar B}}{Y_{2,\eq}Y_{B,\eq}^2}Y_{1,\eq}\right)\nl
    -\GSB^{(2)}\left(\frac{Y_{\bar B}}{Y_{B,\eq}}Y_2-\frac{Y_B^2}{Y_{B,\eq}^2}Y_{2,\eq}\right)-\GSB^{(2)}\left(\frac{Y_B}{Y_{B,\eq}}Y_2-\frac{Y_{\bar B}^2}{Y_{B,\eq}^2}Y_{2,\eq}\right)\nl
    +\GSO\left(\frac{Y_B}{Y_{B,\eq}}Y_1-\frac{Y_2Y_B}{Y_{2,\eq}Y_{B,\eq}}Y_{1,\eq}\right)+\GSO\left(\frac{Y_{\bar B}}{Y_{B,\eq}}Y_1-\frac{Y_2Y_{\bar B}}{Y_{2,\eq}Y_{B,\eq}}Y_{1,\eq}\right).
\end{align}
For the processes $\psi_2\rightarrow udd$, $\psi_2\rightarrow\bar u\bar d\bar d$, $\psi_2\bar q\rightarrow qq$, and $\psi_2q\rightarrow\bar q\bar q$, the terms in \eqref{Y2_full} take the same form as \eqref{Y1_full}, but with the decay/scattering rates replaced by the corresponding rates for $\psi_2$ [denoted by a superscript $(2)$].  For the processes $\psi_1\rightarrow\psi_2u\bar u$, $\psi_1u\rightarrow\psi_2u$, and $\psi_1\bar u\rightarrow\psi_2\bar u$, on the other hand, the terms in \eqref{Y2_full} are exactly the opposites of the terms in \eqref{Y1_full}, as these processes interchange $\psi_1$ and $\psi_2$.  Finally, the evolution of $Y_B$ is governed by
\begin{align}\label{eq:YB_full}
    \dot Y_B&=\GDB\left(Y_1-\frac{Y_B^3}{Y_{B,\eq}^3}Y_{1,\eq}\right)+\GDB^{(2)}\left(Y_2-\frac{Y_B^3}{Y_{B,\eq}^3}Y_{2,\eq}\right)+\frac\GDO3\left(Y_1-\frac{Y_2Y_BY_{\bar B}}{Y_{2,\eq}Y_{B,\eq}^2}Y_{1,\eq}\right)\nl
    +\frac{2\GSB}3\left(\frac{Y_{\bar B}}{Y_{B,\eq}}Y_1-\frac{Y_B^2}{Y_{B,\eq}^2}Y_{1,\eq}\right)-\frac\GSB3\left(\frac{Y_B}{Y_{B,\eq}}Y_1-\frac{Y_{\bar B}^2}{Y_{B,\eq}^2}Y_{1,\eq}\right)\nl
    +\frac{2\GSB^{(2)}}3\left(\frac{Y_{\bar B}}{Y_{B,\eq}}Y_2-\frac{Y_B^2}{Y_{B,\eq}^2}Y_{2,\eq}\right)-\frac{\GSB^{(2)}}3\left(\frac{Y_B}{Y_{B,\eq}}Y_2-\frac{Y_{\bar B}^2}{Y_{B,\eq}^2}Y_{2,\eq}\right)-\GSoff Y_{B,\eq}\left(\frac{Y_B^3}{Y_{B,\eq}^3}-\frac{Y_{\bar B}^3}{Y_{B,\eq}^3}\right),
\end{align}
with a similar equation for $Y_{\bar B}$.  The terms in \eqref{YB_full} correspond to: $\psi_1\rightarrow udd$, $\psi_2\rightarrow udd$, $\psi_1\rightarrow\psi_2u\bar u$, $\psi_1\bar q\rightarrow qq$, $\psi_1q\rightarrow\bar q\bar q$, $\psi_2\bar q\rightarrow qq$, $\psi_2q\rightarrow\bar q\bar q$, and $udd\rightarrow\bar u\bar d\bar d$, respectively.  Note that the quarks carry baryon number 1/3, so some processes create/destroy a fractional baryon abundance.

Now let us assume that the baryons and anti-baryons are close to equilibrium, that is, we can write
\begin{align}
Y_B&=Y_{B,\eq}+\frac{Y_{\Delta B}}2\\
Y_{\bar B}&=Y_{B,\eq}-\frac{Y_{\Delta B}}2
\end{align}
with $Y_{\Delta B}\ll Y_{B,\eq}$.  Moreover, let us take the decay asymmetry of $\psi_1$ to be small, $\GDDB\ll\GDB$, and set $\GDB^{(2)}=\GDBB^{(2)}$, since $\psi_2$ has no decay asymmetry at one-loop order.  Then \eqrefRange{Y1_full}{Y2_full} simplify to \eqrefRange{Y1evol}{Y2evol}, and taking the difference between \eqref{YB_full} and the corresponding equation for $Y_{\bar B}$ yields
\begin{align}\label{eq:YdelB_evol_app}
    \dot Y_{\Delta B}&=\Gamma_{D,\Delta B}(Y_1-Y_{1,\eq})-\left(3\Gamma_{D,B}Y_{1,\eq}+\Gamma_{S,B}(Y_1+2Y_{1,\eq})\right)\frac{Y_{\Delta B}}{Y_{B,\eq}}\nl
   -\left(3\Gamma_{D,B}^{(2)}Y_{2,\eq}+\Gamma_{S,B}^{(2)}(Y_2+2Y_{2,\eq})\right)\frac{Y_{\Delta B}}{Y_{B,\eq}}-6\GSoff Y_{\Delta B}.
\end{align}
This is precisely \eqref{YdelB_evol} with an additional term representing off-shell baryon-violating processes.  Although we omit discussion of this term in the main text, all numerical evolutions are performed with \eqref{YdelB_evol_app} to ensure that it has a negligible effect.

As discussed in the main text, \eqref[s]{Y1evol}, (\ref{eq:Y2evol}) and (\ref{eq:YdelB_evol_app}) are evolved by making the change of independent variable from time to temperature, given by \eqref{change}.  We compute the Hubble rate for a radiation-dominated universe as
\begin{equation}
    H(T)=\sqrt{\frac{\pi^2g_{*\rho}(T)}{90}}\frac{T^2}\Mpl.
\end{equation}
The thermal degrees of freedom are taken from \citeR{Husdal_2016}; $g_{*s}$ enters the entropy density and $g_{*\rho}$ the radiation energy density.  The system is initialized in equilibrium [see \eqrefRange{Y1init}{YdelB_init}] at a high temperature $T_0$ where scatterings are efficient, and then evolved until $\psi_1$ and $\psi_2$ have negligible abundances.  We confirm explicitly that the initial temperature satisfies $T_0\ll M$, and impose the requirement that $Y_1$ and $Y_2$ have fallen below $1\%$ of their initial values by $T_\mathrm{BBN}=1\,\mathrm{MeV}$.

\end{document}